\documentclass[11pt,letterpaper]{article}

\usepackage{amsmath,amsthm}

\usepackage{arxiv}
\usepackage{wishnet_macros}

\usepackage{graphicx}
\usepackage[percent]{overpic}
\usepackage{tikz}
\usepackage{booktabs}
\usepackage{float}
\usepackage{placeins}

\graphicspath{{./images/}}

\usepackage{nicefrac}
\usepackage{authblk}
\usepackage{url}

\usepackage{hyperref}

\hypersetup{
    colorlinks=true,
    linkcolor=MidnightBlue,
    citecolor=MidnightBlue,
    urlcolor=MidnightBlue
}

\begin{document}

\pagestyle{plain}

\title{WISH-Net: A Hierarchical Latent Variable Model for
Individual-Specific Network Associations with Outcomes}

\author[1]{Yueming Liu\thanks{
    Corresponding author: Yueming Liu.
    Email: \texttt{yueming.liu@northwestern.edu}
}}

\author[1]{Nathan P. Gill}
\author[2]{Raji Balasubramanian}
\author[1]{Denise M. Scholtens}

\affil[1]{Division of Biostatistics and Informatics,
Department of Preventive Medicine,
Northwestern University Feinberg School of Medicine,
Chicago, IL, USA}

\affil[2]{Department of Biostatistics and Epidemiology,
University of Massachusetts Amherst,
Amherst, MA, USA}

\date{}

\maketitle


\begin{abstract}

Subject-level heterogeneity in conditional dependence, represented by precision matrices, may provide important information beyond marginal feature effects, particularly when network variation is associated with an outcome of interest. Existing graphical modeling methods primarily focus on estimating population- or group-level precision matrices, leaving limited tools for directly modeling individualized conditional dependence and its relationship with outcomes.

We propose WISH-Net (Wishart Inference for Subject-specific Heterogeneous Networks), a hierarchical latent variable framework for outcome-associated individualized graphical modeling. Each subject's latent precision matrix follows a Wishart distribution centered on a population-level component with covariate-dependent deviations, allowing subject characteristics to explain systematic heterogeneity in conditional dependence. Subject-specific partial correlations derived from these matrices are incorporated into a regression model for a continuous outcome alongside the original features. Estimation uses a Monte Carlo EM procedure combining posterior sampling of latent precision matrices with numerical optimization of model parameters.

Simulations demonstrate recovery of outcome-relevant dependence features in low-dimensional settings. In an application to metabolomics data from the Hyperglycemia and Adverse Pregnancy Outcome (HAPO) study, the method identifies individualized partial-correlation patterns among maternal metabolites, informed by maternal glucose and body mass index, that provide insight into newborn adiposity beyond marginal metabolite effects alone. WISH-Net offers a probabilistic, interpretable framework for relating subject-specific conditional dependence to continuous outcomes. Code for WISH-Net is publicly available on GitHub.

\end{abstract}



\section{Introduction}

Multivariate data arise routinely in biomedical, clinical, and molecular studies, where scientific interest often lies not only in the marginal associations of individual variables with an outcome but also in how variables interact with one another. Gaussian graphical models provide a principled framework for studying such relationships through the precision matrix, whose off-diagonal entries encode relationships between variables conditional on all remaining variables.\citep{Whittaker1990}. In many applications, however, the assumption of a common dependence structure across all subjects may be overly restrictive. Conditional dependence patterns among multivariate features, such as biomarkers, metabolites, and imaging measurements, may vary across individuals according to demographic, clinical, environmental, or biological characteristics. Moreover, such subject-specific network variation may contain information relevant to an outcome of interest beyond the marginal effects of the variables themselves. These considerations motivate the need for statistical models that can simultaneously accommodate individualized conditional dependence networks, incorporate subject-level covariates that explain network heterogeneity, and assess how subject-specific network features relate to an outcome.

A large body of work has focused on estimating sparse Gaussian graphical models at the population level. A foundational example is the graphical lasso, which estimates a sparse precision matrix by maximizing an $\ell_1$-penalized Gaussian log-likelihood, typically penalizing the off-diagonal entries of the precision matrix to encourage sparsity \citep{friedman2008sparse}. Related approaches, such as neighborhood selection and sparse partial correlation estimation, similarly aim to recover sparse conditional dependence structure in high-dimensional settings \citep{Meinshausen2006,Peng2009}. These methods are computationally efficient and provide useful tools for edge selection and network estimation. However, by estimating a single population-level graph, they implicitly assume that the conditional dependence structure is shared across subjects. This limits their ability to characterize subject-level heterogeneity or to explain how network structure varies with external covariates.

Extensions of sparse graphical modeling have considered settings with multiple related populations or predefined groups. For example, the joint graphical lasso estimates several precision matrices simultaneously across classes while borrowing information across groups by encouraging similarity in either edge values or sparsity patterns \citep{Danaher2014}. More generally, joint estimation methods for multiple graphical models allow dependence structures to differ across conditions while retaining shared features across related networks \citep{Guo2011}. These approaches are useful when observations can be partitioned into known groups, such as disease and control samples. However, they model heterogeneity at the group rather than individual level, limiting their ability to capture subject-specific networks and continuous covariate-driven variation in conditional dependence.

Another line of work aims to reconstruct sample-specific networks. A representative example is LIONESS, which estimates an individualized network by comparing an aggregate network fitted using all samples with an aggregate network fitted after leaving out the target sample \citep{kuijjer2019estimating}. Under a linear interpolation argument, the contribution of each sample to the aggregate network can then be used to obtain a sample-specific network estimate. This framework provides a practical way to explore individual-level network heterogeneity using existing network reconstruction tools. However, LIONESS is not itself a generative probabilistic model for subject-specific precision matrices. The individualized network is obtained indirectly through repeated aggregate network estimation rather than through a subject-level likelihood-based formulation. In addition, covariates are not explicitly modeled as drivers of network variation, and associations between individualized networks and outcomes are typically assessed only in a secondary downstream analysis.

More closely related to our setting are covariate-dependent graphical models, which allow the graph structure or precision matrix to vary with subject-level predictors. For example, Bayesian edge regression models edge-specific precision functions as covariate-dependent quantities and use shrinkage priors to identify graph features that vary across individuals \citep{Wang2022}. Other covariate-dependent Gaussian graphical model frameworks also seek to characterize how conditional dependence structure changes over covariate space \citep{Ni2022}. These methods represent an important step toward modeling network heterogeneity beyond fixed group labels. Much of this literature focuses primarily on graph recovery, edge selection, or the characterization of covariate-dependent network structures themselves. In many biomedical studies, however, the scientific objective is driven by a downstream outcome, where the goal is not only to estimate heterogeneous networks but also to determine whether subject-specific conditional dependence patterns are associated with a phenotype or clinical response.

In this paper, we propose WISH-Net (Wishart-based Individual-Specific Hierarchical Network Model), a hierarchical latent variable framework for outcome-associated individualized graphical modeling. For each individual, we introduce a latent precision matrix that represents the subject-specific conditional dependence structure among multivariate features. The latent precision matrix is modeled through a Wishart distribution centered around a population-level precision component with covariate-dependent deviations, allowing subject characteristics to explain systematic heterogeneity in network structure while preserving a coherent matrix-valued formulation. Subject-specific partial correlations derived from the latent precision matrix are then incorporated as network-based predictors in a regression model for a continuous outcome, together with the original features. 

The proposed framework integrates several directions in graphical modeling within a unified outcome-associated framework. It retains the conditional-dependence interpretation of Gaussian graphical models while allowing the network to vary across subjects. It extends beyond group-level multiple-graph methods by modeling heterogeneity at the individual level and allowing subject-level covariates to explain systematic variation in network structure. In contrast to sample-specific reconstruction approaches, individualized precision matrices are introduced through a likelihood-based hierarchical formulation rather than inferred indirectly from aggregate network estimates. The framework also complements covariate-dependent graph estimation methods by directly linking individualized conditional dependence features to an outcome, rather than focusing solely on edge recovery or network characterization.

We develop a Monte Carlo Expectation-Maximization (EM)-style estimation procedure that combines posterior sampling of latent precision matrices with optimization of model parameters. Through simulation studies, we assess the ability of the proposed method to recover outcome-relevant conditional dependence features and estimate covariate-driven network variation in low-dimensional settings. We then apply the method to metabolomics data from the Hyperglycemia and Adverse Pregnancy Outcome (HAPO) study \citep{hapo2008} to investigate whether individualized partial-correlation structures among maternal metabolites, informed by maternal glucose and body mass index, provide insight into newborn adiposity beyond marginal metabolite effects alone.

\section{WISH-Net: Hierarchical Latent Network Model}

We formulate WISH-Net as a hierarchical latent variable model that jointly characterizes individual-specific conditional dependence structures and their associations with continuous outcomes. Let $i=1,\ldots,n$ index subjects. For subject $i$, let $\Xb_i=(X_{i1},\ldots,X_{ir})^\top\in\mathbb{R}^r$ denote the multivariate feature vector whose conditional dependence structure is of interest, $y_i\in\mathbb{R}$ a continuous outcome, and $\Zb_i=(Z_{i1},\ldots,Z_{id})^\top\in\mathbb{R}^d$ a vector of subject-level covariates potentially associated with network heterogeneity. Let $\Thetab_i\in\mathbb{S}_{++}^r$ denote the latent subject-specific precision matrix, whose off-diagonal entries characterize conditional dependence relationships among the components of $\Xb_i$. Here, $\mathbb{S}_{++}^r$ denotes the space of $r\times r$ symmetric positive-definite matrices. For notational convenience, let $p=\frac{r(r+1)}{2}$ and $q=\frac{r(r-1)}{2}$ denote the numbers of entries in the lower triangular
and strictly lower triangular parts, respectively, of a symmetric $r\times r$ matrix.

For a matrix $\A\in\mathbb{S}^r$, where $\mathbb{S}^r$ denotes the space of $r\times r$ real symmetric matrices, let $\vech(\A)\in\mathbb{R}^p$ denote the vector formed by stacking its lower-triangular entries, including the diagonal, and let $\vech^{-1}:\mathbb{R}^p\rightarrow\mathbb{S}^r$ denote the corresponding inverse operator. We model the latent subject-specific precision matrices through a covariate-dependent Wishart distribution,
\begin{align}
\Thetab_i \sim W_r\left(\frac{1}{b} \left[\Thetab +  \vechinv(\W\Z_i)\right], b\right),
\label{eq:wishart_prior}
\end{align}
where $W_r(S,b)$ denotes the $r$-dimensional Wishart distribution with scale matrix $S$ and $b$ degrees of freedom, $\Thetab\in\mathbb{S}_{++}^r$ represents the shared population-level baseline precision matrix, $\W\in\mathbb{R}^{p\times d}$ characterizes covariate-dependent network perturbations, and $b>r-1$ is the degrees-of-freedom. We assume a dominant population-level structure, with sufficiently small covariate-dependent perturbations to ensure positive definiteness of the Wishart scale matrices. Under this parameterization, $E(\Thetab_i\mid\Zb_i)=\Thetab+\vech^{-1}(\W\Zb_i)$, allowing systematic subject-level variation around a shared population structure.

\begin{figure}[!htbp]
    \centering
    \includegraphics[width=\textwidth]{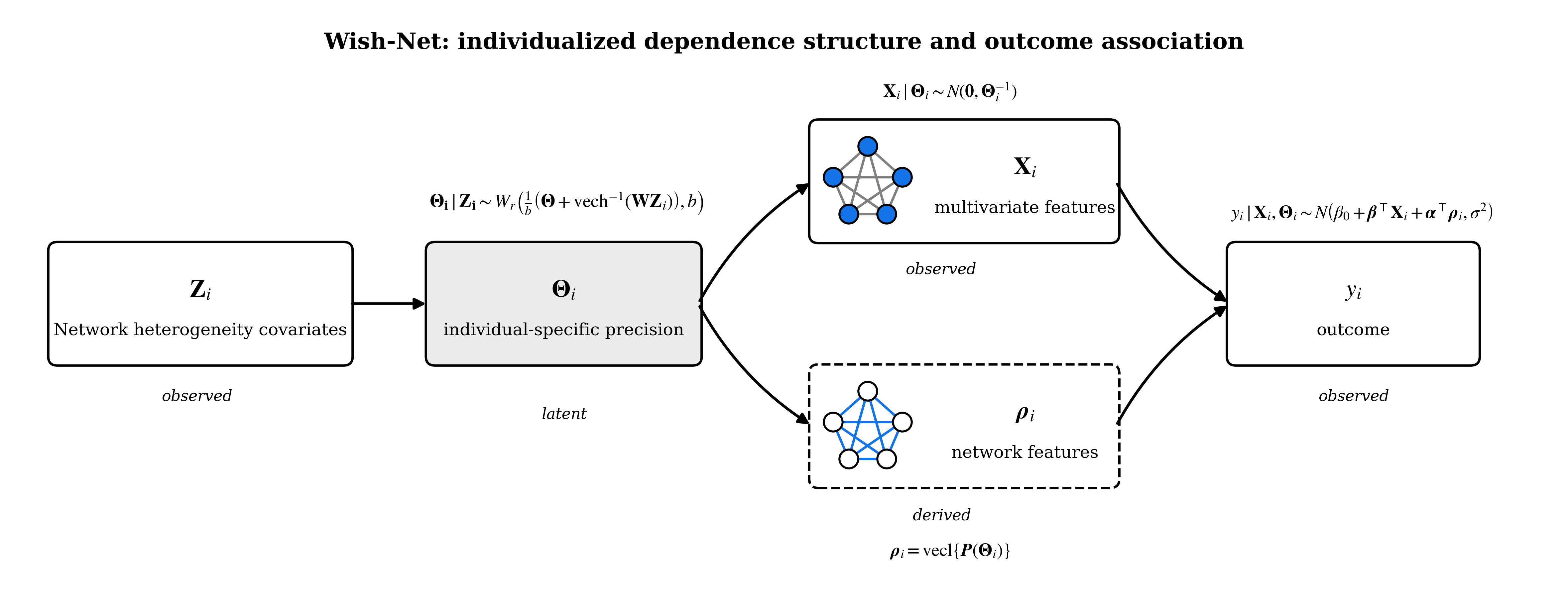}
    \caption{Schematic representation of the Wish-Net model. The blue nodes denote the multivariate features \(\mathbf{X}_i\), whereas the blue edges denote subject-specific conditional dependencies encoded by the partial-correlation features \(\boldsymbol{\rho}_i\).}
    \label{fig:wishnet_model}
\end{figure}

Conditional on the latent precision matrix, the observed feature vector follows a mean-zero multivariate Gaussian distribution,
\begin{align}
\X_i \mid  \Thetab_i \sim N(0, \Thetab_i^{-1}).
\label{eq:gaussian_layer}
\end{align}
To characterize individual-specific network associations, let $\Pb(\Thetab_i)$ denote the partial correlation matrix corresponding to $\Thetab_i$, with unit diagonal and off-diagonal entries given by
\[
[\Pb(\Thetab_i)]_{kl}
=
-\frac{(\Thetab_i)_{kl}}
{\sqrt{(\Thetab_i)_{kk}(\Thetab_i)_{ll}}},
\qquad k\neq l.
\]
For any matrix $\A\in\mathbb{R}^{r\times r}$, let $\vecl(\A)\in\mathbb{R}^{q}$ denote the vector obtained by stacking its strictly lower-triangular entries. Applied to a partial correlation matrix, this operator provides a compact representation of all pairwise conditional associations. We define $\boldsymbol{\rho}_i=\vecl{\Pb(\Thetab_i)}\in\mathbb{R}^q$ as the vector of individual-specific partial correlations. The continuous outcome is modeled as
\begin{align}
y_i \mid \X_i, \Thetab_i \sim N(\beta_0 + \betab^\top \X_i + \alphab^\top \boldsymbol{\rho}_i, \sigma^2),
\label{eq:regression_layer}
\end{align}

where $\beta_0$ is the intercept, $\betab\in\mathbb{R}^r$ denotes feature-level effects, and $\alphab\in\mathbb{R}^q$ captures network–outcome associations through individual-specific partial correlations, conditional on observed feature values. The full collection of model parameters is denoted by $\thetab=\{\beta_0,\betab,\alphab,\Thetab,\W,\sigma,b\}$. A schematic representation of the Wish-Net is provided in Figure~\ref{fig:wishnet_model}.

\section{Parameter Estimation via Monte Carlo EM}

For notational convenience, let $\y=\{y_i\}_{i=1}^n$, $\X=\{\X_i\}_{i=1}^n$, $\Z=\{\Z_i\}_{i=1}^n$, and $\Thetab_{1:n}=\{\Thetab_i\}_{i=1}^n$. Integrating out the latent subject-specific precision matrices
$\Thetab_{1:n}$ yields the observed-data likelihood:
$
p(\y,\X\mid\Z,\thetab)
=
\int_{\Thetab_{1:n}\succ0}
p(\y,\X,\Thetab_{1:n}\mid\Z,\thetab)
\,d\Thetab_{1:n}.
$
Direct evaluation is generally intractable. We therefore employ a Monte Carlo expectation–maximization (MCEM) algorithm to obtain maximum likelihood estimates of the model parameters. The complete-data likelihood, conditional on the observed covariates \(\Z\), factorizes as
\[
p(\y,\X,\Thetab_{1:n}\mid\Z,\thetab)
=
\prod_{i=1}^n
p(y_i\mid\X_i,\Thetab_i,\thetab)
p(\X_i\mid\Thetab_i)
p(\Thetab_i\mid\Z_i,\thetab).
\]

The EM algorithm \citep{dempster1977} alternates between computing the expected complete-data log-likelihood conditional on observed data and maximizing this expectation to update model parameters. At iteration $t$, the MCEM algorithm proceeds as follows:

\begin{itemize}
\item \textbf{E-step:}
Given the current parameter estimate $\thetab^{(t)}$, compute the conditional expectation of the complete-data log-likelihood,
\begin{align}
Q(\thetab|\thetab^{(t)})
&=
\EE_{\Thetab_{1:n}\mid\y,\X,\Z,\thetab^{(t)}}
\left[
\log p(\y,\X,\Thetab_{1:n}\mid\Z,\thetab)
\right].
\label{eq:e_step}
\end{align}
Because these conditional expectations are not available in closed form, we approximate them using Monte Carlo samples from $p(\Thetab_i\mid y_i,\X_i,\Z_i,\thetab^{(t)})$, resulting in a Monte Carlo EM procedure \citep{wei1990}.
\item \textbf{M-step:}
Update the parameter estimates by maximizing the resulting
$Q$-function,
\begin{align}
\thetab^{(t+1)}
=
\argmax_{\thetab}
Q(\thetab\mid\thetab^{(t)}).
\label{eq:m_step}
\end{align}
\end{itemize}

At each EM iteration, we evaluate the observed marginal log-likelihood to monitor convergence. To reduce Monte Carlo variability, we exploit the Gaussian--Wishart conjugacy and write
\begin{align*}
p\left(\X_i,y_i\mid \Z_i,\thetab^{(t)}\right)
&=
p\left(\X_i\mid \Z_i,\thetab^{(t)}\right)
\EE_{\Thetab_i\mid \X_i,\Z_i,\thetab^{(t)}}
\left[
p\left(y_i\mid \X_i,\Thetab_i,\thetab^{(t)}\right)
\right].
\end{align*}
Under the Wishart and Gaussian specifications in Equations~\eqref{eq:wishart_prior} and~\eqref{eq:gaussian_layer}, respectively, the conditional distribution of the latent precision matrix given the observed features is
\begin{align*}
    \Thetab_i\mid \X_i,\Z_i,\thetab^{(t)}
\sim
W_r
\left(
\left[
{b^{(t)}}\mathbf{\left[\Thetab^{(t)} +  \vechinv\left(\W^{(t)}\Z_i\right)\right]}^{-1}
+
\X_i\X_i^\top
\right]^{-1},
\,b^{(t)}+1
\right).
\end{align*}
For each subject, we generate $L$ independent draws $\left\{\widetilde{\Thetab}_i^{(l)}\right\}_{l=1}^L$ from this conditional distribution and approximate the observed-data log-likelihood as
\begin{align*}
\log p\left(\X,\y\mid\Z,\thetab^{(t)}\right)
&\approx
\sum_{i=1}^n
\Bigg[
\log p\left(\X_i\mid\Z_i,\thetab^{(t)}\right)
+
\log\left\{
\frac{1}{L}
\sum_{l=1}^L
p\left(
y_i\mid
\X_i,
\widetilde{\Thetab}_i^{(l)},
\thetab^{(t)}
\right)
\right\}
\Bigg].
\end{align*}

The marginal density $p(\X_i\mid\Z_i,\thetab^{(t)})$ is available in closed form under the Gaussian–Wishart specification, with its derivation and explicit expression provided in Appendix A.

\subsection{E-step: Monte Carlo Approximation of the Q-function}
\subsubsection{Derivation of the Q-function}
The E-step in Equation \eqref{eq:e_step} requires computing the expected complete-data log-likelihood under the posterior distribution $p(\Thetab_{1:n}\mid \y, \X, \Z, \thetab^{(t)})$. For each subject $i$, the conditional posterior distribution of $\Thetab_i$ is 
\begin{align*}
p\left(\Thetab_{i}\mid y_i, \X_i, \Z_i, \thetab^{(t)}\right)
&=
\frac{p\left(y_i, \X_i, \Thetab_{i} \mid \Z_i, \thetab^{(t)}\right)}{p\left(y_i, \X_i \mid \Z_i, \thetab^{(t)}\right)}.
\end{align*}
The denominator involves the integral 
$
p\left(y_i, \X_i \mid \Z_i, \thetab^{(t)}\right) = \int_{\Thetab_{i} \succ 0} p\left(y_i, \X_i, \Thetab_{i} \mid \Z_i, \thetab^{(t)}\right) d\Thetab_{i},  
$
which is intractable due to the integration over the latent precision matrix $\Thetab_{i}$. To overcome this, we approximate the Q function using Monte Carlo integration, replacing the exact expectation with an empirical average of the complete-data log-likelihood evaluated at posterior samples of $\Thetab_{i}$:
\[
\hat{Q}\left(\thetab \mid \thetab^{(t)}\right)
=
\sum_{i = 1}^n \left( \frac{1}{M} \sum_{m = 1}^M 
\left[
\log p\left(y_i, \X_i, \Thetab_i^{(m)} \mid \Z_i, \thetab\right)
\right]\right).
\]
Here, $\left\{\Thetab_i^{(m, t)}\right\}_{m = 1}^M$ are posterior samples generated via MCMC methods. The Q-function can be approximated explicitly as 
\begin{align*}
\hat{Q}(\thetab \mid \thetab^{(t)})
&=
\sum_{i = 1}^n \left( \frac{1}{M} \sum_{m = 1}^M 
\left[
\log 
p(y_i \mid \X_i, \Thetab_i^{(m, t)}, \thetab) + 
\log p\left(\X_i \mid \Thetab_i^{(m, t)}\right) + 
\log p\left(\Thetab_i^{(m, t)} \mid \Z_i, \thetab \right)
\right]\right),
\end{align*}
and the three terms are given by
\begin{align}
\log 
p\left(y_i \mid \X_i, \Thetab_i^{(m, t)}, \thetab\right)
=
- \log \sigma
-
\frac{1}{2 \sigma^2} 
\left(y_i - \beta_0 - \betab^\top \X_i - \alphab ^\top \rhob_i^{(m, t)}
\right)^2 
+ C_1
\label{eq:regression_log}
\end{align}
\begin{align}
\log p\left(\X_i \mid \Thetab_i^{(m, t)}\right) 
=
\frac{1}{2}\log \det \Thetab_i^{(m, t)}
-
\frac{1}{2} \X_i^\top \Thetab_i^{(m, t)} \X_i + C_2
\label{eq:gaussian_log}
\end{align}
\begin{align}
\log p\left(\Thetab_i^{(m, t)}\mid \Z_i, \thetab \right)
&=
\frac{b - r - 1}{2} \log \det \Thetab_i^{(m, t)} 
-
\frac{b}{2} \tr \left(\left(\Thetab + \vech^{-1} \left(\W\Z_i\right))^{-1}\Thetab_i^{(m, t)}\right)\right)
\\&\quad-
\frac{b}{2} \log \det (\Thetab + \vech^{-1} \left(\W\Z_i\right)) + C_3(b)
\label{eq:wishart_log}
\end{align}
where $C_1 = -\frac{1}{2} \log 2 \pi$, $C_2 = -\frac{r}{2} \log 2\pi$ and $C_3(b) = -\frac{br}{2} \log 2 + \frac{br}{2} \log b - \log \Gamma_r(\frac{b}{2})$.

\subsubsection{MCMC Sampling from the Posterior \texorpdfstring{$p\left(\Thetab_i \mid y_i, \X_i, \ 
\Z_i, \boldsymbol{\theta}^{(t)}\right)$}{MCMC Posterior Sampling}}

For each subject $i=1,\ldots,n$, the conditional posterior distribution of the latent precision matrix at iteration $t$ is given by
\begin{align*}
p\left(
\Thetab_i \mid y_i,\X_i,\Z_i,\thetab^{(t)}
\right)
&\propto
p\left(
    y_i \mid \X_i,\Thetab_i,\thetab^{(t)}
\right)
p\left(\X_i\mid\Thetab_i\right)
p\left(
    \Thetab_i\mid\Z_i,\thetab^{(t)}
\right),
\end{align*}
Substituting the corresponding model densities and collecting terms involving $\Thetab_i$, the posterior density is proportional to
\begin{align}
p\left(
    \Thetab_i\mid y_i,\X_i,\Z_i,\thetab^{(t)}
\right)
\nonumber
&\propto
|\Thetab_i|^{(b^{(t)}-r)/2}
\exp\Bigg\{
-\frac{1}{2(\sigma^{(t)})^2}
\Big[
y_i-\beta_0^{(t)}
-\left(\betab^{(t)}\right)^\top\X_i
-\left(\alphab^{(t)}\right)^\top
\rhob_i
\Big]^2
\nonumber\\
&\qquad
-\frac{1}{2}
\tr\left[
\left\{
b^{(t)}
\left(\mathbf{
\Thetab^{(t)}
+
\vech^{-1}\left(\W^{(t)}\Z_i\right)}_i^{(t)}\right)^{-1}
+
\X_i\X_i^\top
\right\}\Thetab_i
\right]
\Bigg\}.
\label{eq:posterior_kernel}
\end{align}
In the following, we reparameterize the posterior using a Cholesky decomposition, which maps sampling over positive definite matrices to sampling in Euclidean vector space, and then apply the Hamiltonian Monte Carlo (HMC) algorithm \citep{duane1987hybrid, neal2011mcmc}. 

To ensure the positive definiteness of $\{\Thetab_i\}_{m = 1}^M$  which are sampled from the MCMC algorithm, we employ Cholesky decomposition. Any positive definite matrix $\A$ can be uniquely decomposed as $\A= \Lb\Lb^T$, where $\Lb$ is a lower triangular matrix with strictly positive diagonal elements. We define the mapping $\mathcal{G}: \RR^{r(r + 1)/2} \rightarrow \RR^{r(r + 1)/2}$, which maps a vector $\vl$ to the vector formed by the lower triangular entries of a positive definite matrix $\A \in S^r_{++}$ via
$
\Tilde{\vl} = \mathcal{G}(\vl) = \vech\left(L(\vl)L(\vl)^{\top}\right),
$
where the mapping $L: \RR^{r(r + 1)/2} \rightarrow \RR^{r \times r}$ is constructed as:
$$
L(\vl) = \vecld^{-1}(\vl) + \Diag \left(
\text{softplus}(\text{diag} (\text{vecld}^{-1}(\vl))) - \text{diag}(\text{vecld}^{-1}(\vl))
\right).
$$

The operator $\vecld$ stacks the lower–triangular entries of a matrix (including the diagonal) into a vector in $\mathbb{R}^{r(r+1)/2}$. Its inverse, $\vecld^{-1}:\mathbb{R}^{r(r+1)/2} \to \mathbb{R}^{r \times r}$, reconstructs a lower–triangular matrix from a vector $l$ of entries arranged in column–major order. We also use $\Diag:\mathbb{R}^r \to \mathbb{R}^{r \times r}$ to denote the operator that creates a diagonal matrix with the given vector on its diagonal, and $\diag:\mathbb{R}^{r \times r} \to \mathbb{R}^r$ to extract the diagonal of a matrix into a vector. To enforce positivity of the diagonal elements—and hence the positive definiteness of $\mathcal{G}(\vl)$, we apply the transformation $\mathrm{softplus}(x) = \log(1 + e^x)$.

For each subject $i$, the posterior distribution is supported on $\Thetab_i \in \mathbb{S}_{++}^r$. We first represent $\Thetab_i$ via its half-vectorization $\tilde{\vl_i} = \vech(\Thetab_i)$, then reparameterize further using $\vl_i = \mathcal{G}^{-1}(\tilde{\vl_i})$. Since $\mathcal{G}$ is bijective and differentiable, by the change of variables, we have
\[
p\left(\vl_i \mid y_i, \X_i, \Z_i, \thetab\right) 
=
p\left(\tilde{\vl_i} \mid y_i, \X_i, \Z_i, \thetab\right) \left| \det J_{\mathcal{G}}(\vl_i) \right|.
\]

The full derivation is included in the Appendix B. By parameterizing $\Thetab_i$ using the vector through the mapping $\mathcal{G}$, we transform the constrained sampling problem over the space of symmetric positive definite matrices $S_{++}^r$ into an unconstrained sampling problem in Euclidean space $\RR^{\frac{r (r + 1)}{2}}$. The unconstrained MCMC samples $\{\vl_i^{(m, t)}\}_{m=1}^M$ are then mapped through $\vech^{-1} \left(\mathcal{G}(\vl_i^{(m, t)})\right)$ to yield the corresponding positive definite matrix samples $\{\Thetab_i^{(m, t)}\}_{m=1}^M$.

We employ Hamiltonian Monte Carlo (HMC) sampling \citep{duane1987hybrid,neal2011mcmc} to efficiently explore the high-dimensional posterior distribution. HMC requires gradients of the log-posterior density, which we derive analytically to facilitate efficient sampling. The explicit gradient expressions, detailed derivations, and pseudocode for the HMC sampling procedure are provided in Appendix B. As posterior sampling constitutes the dominant computational cost of the E-step, its overall complexity is approximately $O\big(n(M_0+M)Lr^4\big)$, where $M_0$ and $M$ denote the numbers of burn-in and retained samples per subject, respectively, and $L$ is the number of leapfrog steps per HMC iteration.

\subsection{M-step: Optimization of the Penalized Q-Function}

In the M-step of the EM algorithm, we evaluate $\thetab^{(t + 1)}$ by solving the Equation \eqref{eq:m_step}. Due to the hierarchical structure of the model, this optimization naturally decomposes into two independent subproblems for parameter set $\{\beta_0, \betab, \alphab, \sigma\}$, $\{\Thetab, \Wb, b\}$, leading to the following decomposition of $\hat{Q}(\boldsymbol{\theta} \mid \boldsymbol{\theta}^{(t)})$:
\begin{align*}
\hat{Q}(\thetab|\thetab^{(t)})
&=
\underbrace{\frac{1}{M} \sum_{i = 1}^n  \sum_{m = 1}^M
\log 
p(y_i| \beta_0, \betab, \alphab, \sigma, \Xb_i, \Thetab_i^{(m, t)})}_{\mathcal{L}_1(\beta_0, \betab, \alphab, \sigma)} 
\\&+
\frac{1}{M}\sum_{i = 1}^n \sum_{m = 1}^M 
\log p\left(\Xb_i | \Thetab_i^{(m, t)}\right) 
\\&+ 
\underbrace{
\frac{1}{M} \sum_{i = 1}^n  \sum_{m = 1}^M 
\log p\left(\Thetab_i^{(m, t)}| \Thetab, \Wb, b, \Zb_i \right)}_{\mathcal{L}_2(\Thetab, \Wb, b)}.
\end{align*}
Then we update $\beta_0^{(t + 1)}, \betab^{(t + 1)}, \alphab^{(t + 1)}, \sigma^{(t + 1)}$ and $\Thetab^{(t + 1)}, \Wb^{(t + 1)}, b^{(t + 1)}$ by solving the following 
\begin{align}
  \beta_0^{(t + 1)}, \betab^{(t + 1)}, \alphab^{(t + 1)}, \sigma^{(t + 1)} = \argmax_{\beta_0, \betab, \alphab, \sigma} \mathcal{L}_1(\beta_0, \betab, \alphab, \sigma)  ,
\label{eq:regression_params}
\end{align}
\begin{align}
\Thetab^{(t + 1)}, \Wb^{(t + 1)}, b^{(t + 1)} = \argmax_{\Thetab, \Wb. b} \mathcal{L}_2
(\Thetab, \Wb, b).
\label{eq:network_params}
\end{align}

\subsubsection{Update of Regression-Related Parameters}
We first consider the regression-related parameters $\{\beta_0,\betab,\alphab,\sigma^2\}$, which admit closed-form updates. At EM iteration $t$, given posterior samples $\{\Thetab_i^{(m,t)}\}_{m=1}^M$ from $p(\Thetab_i\mid y_i,\X_i,\Z_i,\thetab^{(t)})$ for each subject, let
\(
\rhob_i^{(m,t)}
=
\vecl
\Pb\left(\Thetab_i^{(m,t)}\right)
\)
denote the corresponding vector of individual-specific partial correlations. The objective function for the regression-related parameters in Equation~\eqref{eq:regression_params} can be equivalently expressed, up to an additive constant, as
\begin{align*}
\min_{\beta_0,\betab,\alphab,\sigma^2}
\quad
&
\frac{1}{M}
\sum_{i=1}^n
\sum_{m=1}^M
\left[
\frac{1}{2}\log\sigma^2
+
\frac{1}{2\sigma^2}
\left\{
y_i-\beta_0-\betab^\top\X_i
-\alphab^\top\rhob_i^{(m,t)}
\right\}^2
\right].
\end{align*}

Define the augmented regression coefficient vector and design vector, respectively, as
\[
\gammab =
\begin{pmatrix}
\beta_0 & \betab^\top & \alphab^\top
\end{pmatrix}^\top, \qquad
\db_i^{(m,t)} =
\begin{pmatrix}
1 & \X_i^\top & (\rhob_i^{(m,t)})^\top
\end{pmatrix}^\top,
\]
where $\gammab, \db_i^{(m,t)} \in \mathbb{R}^{1+r+q}$. For fixed $\sigma^2$, maximizing the objective with respect to $\gammab$ reduces to a least-squares problem, yielding the closed-form update
\begin{align}
\gammab^{(t+1)}
&=
\left[
\sum_{i=1}^n\sum_{m=1}^M
\mathbf d_i^{(m,t)}
\left(\mathbf d_i^{(m,t)}\right)^\top
\right]^{-1}
\left[
\sum_{i=1}^n\sum_{m=1}^M
\mathbf d_i^{(m,t)}y_i
\right].
\label{eq:gamma_solu}
\end{align}

The residual variance is subsequently updated as
\begin{align}
(\sigma^2)^{(t+1)}
&=
\frac{1}{nM}
\sum_{i=1}^n\sum_{m=1}^M
\left[
y_i-
\left(\gammab^{(t+1)}\right)^\top
\mathbf d_i^{(m,t)}
\right]^2.
\label{eq:sigma_solu}
\end{align}

These expressions provide closed-form updates for the regression coefficients and residual variance at each Monte Carlo EM iteration.

\subsubsection{Update of Network-related Parameters}

The optimization problem for the network-related parameters in Equation~\eqref{eq:network_params} can be equivalently expressed, up to an additive constant, as

\begin{align}
\min_{\Thetab,\Wb,b}\quad
\frac{1}{M}\sum_{i=1}^n\sum_{m=1}^M
\Bigg[
&-\frac{b-r-1}{2}\log\det\Thetab_i^{(m,t)}
+\frac{b}{2}
\tr\left\{
\Ab_i^{-1}\Thetab_i^{(m,t)}
\right\}
+\frac{b}{2}\log\det\Ab_i
-C_3(b)
\Bigg],
\label{eq:network_objective}
\end{align}
where
\(
\Ab_i=\Thetab+\vech^{-1}(\Wb\Zb_i)\), and 
\(
C_3(b)
=
-\frac{br}{2}\log 2
+\frac{br}{2}\log b
-\log\Gamma_r\left(\frac{b}{2}\right).
\)
We adopt a two-step optimization procedure for the network-related parameters $\{\Thetab,\Wb,b\}$. In the first step, the network structure parameters $\Thetab$ and $\Wb$ are estimated using block coordinate optimization (BCO), alternating between the two parameter blocks while holding the other fixed. Each block subproblem is approximately minimized using mini-batch stochastic gradient optimization with adaptive moment estimation (Adam) \citep{kingma2015adam}, which reduces the computational cost per update and provides adaptive learning rates for the nonlinear optimization problem. In the second step, the degrees-of-freedom parameter $b$ is updated using Adam, conditional on the estimated network structure parameters.

In the first step, the terms involves \(\{\Thetab, \Wb\}\) reduce, up to a positive multiplicative factor, to
\begin{align}
\mathcal J(\Thetab,\Wb)
=
\sum_{i=1}^n
\left[
\tr\left\{
\Ab_i^{-1}\overline{\Thetab}_i^{(t)}
\right\}
+
\log\det\Ab_i
\right],
\label{eq:network_structure_objective}
\end{align}
where
\(
\overline{\Thetab}_i^{(t)}
=
\frac{1}{M}
\sum_{m=1}^M\Thetab_i^{(m,t)}.
\) Within the BCO procedure, both parameter blocks are optimized using mini-batch Adam with analytically derived gradients. To ensure positive definiteness of the baseline precision matrix, $\Thetab$ is parameterized as $\Thetab=\Lb\Lb^\top$, where $\Lb$ is lower triangular with positive diagonal entries enforced through a softplus transformation. The BCO iterations continue until convergence, assessed by changes in the objective function and the Frobenius norms of successive parameter differences. Each epoch of Adam optimization over the full dataset has a computational complexity of $O(n(r^3+r^2d))$, with the overall cost depending on the number of Adam epochs and BCO iterations required for convergence.

In the second step, given the updated network parameters $\Thetab^{(t+1)}$ and $\Wb^{(t+1)}$, the degrees-of-freedom parameter $b$ is updated by minimizing Equation~\eqref{eq:network_objective} with respect to $b$, subject to $b>r-1$. Algorithm~\ref{alg:network_bco} summarizes the two-step optimization procedure. Detailed analytical gradient derivations and additional implementation details are provided in Appendix C.

\begin{algorithm}[htbp]
\captionof{algorithm}{Two-Step Optimization of Network-Related Parameters}
\label{alg:network_bco}
\begin{algorithmic}[1]

\REQUIRE Posterior samples
$\{\Thetab_i^{(m,t)}\}_{i=1,\ldots,n;\,m=1,\ldots,M}$;
current parameters
$\Thetab^{(t)},\Wb^{(t)},b^{(t)}$;
learning rates and convergence tolerances

\ENSURE Updated parameters
$\Thetab^{(t+1)},\Wb^{(t+1)},b^{(t+1)}$

\STATE Compute posterior sample means
$\overline{\Thetab}_i^{(t)}
=M^{-1}\sum_{m=1}^{M}\Thetab_i^{(m,t)}$

\STATE Initialize
$\Thetab^{(0)}\gets\Thetab^{(t)}$,
$\Wb^{(0)}\gets\Wb^{(t)}$, and $k\gets0$

\STATE \textbf{Step 1: Block coordinate optimization}

\REPEAT

    \STATE \textit{Update $\Wb$ with $\Thetab$ fixed}

    \STATE Initialize Adam optimizer for $\Wb$

    \REPEAT
        \STATE Sample mini-batch
        $\mathcal B\subseteq\{1,\ldots,n\}$
        
        \STATE Compute
        $\nabla_{\Wb}\widehat{\mathcal J}_{\mathcal B}
        (\Thetab^{(k)},\Wb)$

        \STATE Update $\Wb$ using Adam

    \UNTIL{inner convergence criterion is satisfied}

    \STATE Set $\Wb^{(k+1)}$
    to the final inner iterate

    \STATE \textit{Update $\Thetab$ with $\Wb$ fixed}

    \STATE Initialize Adam optimizer for
    unconstrained Cholesky parameters

    \REPEAT
    \STATE Sample mini-batch
    $\mathcal B\subseteq\{1,\ldots,n\}$

    \STATE Compute the precision matrix gradient
    $\Gb_{\mathcal B}
    =
    \nabla_{\Thetab}\widehat{\mathcal J}_{\mathcal B}
    (\Thetab,\Wb^{(k+1)})$ 

    \STATE Compute the Cholesky factor gradient
    $\nabla_{\Lb}\widehat{\mathcal J}_{\mathcal B}
    =
    (\Gb_{\mathcal B}+\Gb_{\mathcal B}^{\top})\Lb$

    \STATE Transform the gradient to the unconstrained
    Cholesky parameter space by applying the softplus 
    derivative to the diagonal components

    \STATE Update the unconstrained Cholesky parameters
    using Adam

    \UNTIL{inner convergence criterion is satisfied}

    \STATE Set $\Thetab^{(k+1)}$ to the reconstructed precision matrix
    from the final inner iteration
    
    \STATE Evaluate
    $\mathcal J(\Thetab^{(k+1)},\Wb^{(k+1)})$

    \STATE Set $k\gets k+1$

\UNTIL{BCO convergence criterion is satisfied}

\STATE Set
$\Thetab^{(t+1)}\gets\Thetab^{(k)}$
\STATE Set
$\Wb^{(t+1)}\gets\Wb^{(k)}$

\STATE \textbf{Step 2: Degrees-of-freedom update}

\STATE Initialize Adam optimizer for $b$

\REPEAT

    \STATE Compute
    $\nabla_b\widehat{\mathcal L}(b;
    \Thetab^{(t+1)},\Wb^{(t+1)})$, update $b$ using Adam,
    subject to $b>r-1$

\UNTIL{convergence criterion is satisfied}

\STATE Set $b^{(t+1)}$ to the final iterate

\STATE \textbf{return}
$\Thetab^{(t+1)},\Wb^{(t+1)},b^{(t+1)}$

\end{algorithmic}
\end{algorithm}

\subsection*{Overall MCEM Procedure}

The overall estimation procedure alternates between the Monte Carlo E-step and the penalized M-step until convergence, as summarized in Algorithm~\ref{alg:OverallEM}. At EM iteration \(t\), the E-step generates posterior samples of the individual-specific precision matrices conditional on the current parameter estimates. Conditional on these samples, the M-step updates the regression-related and network-related parameters through the corresponding optimization procedures. The resulting parameter estimates are then carried forward to the next E-step, and this process is repeated until both the objective function and parameter estimates stabilize.

\begin{algorithm}[htbp]
\caption{Monte Carlo EM Algorithm for WISH-Net}
\label{alg:OverallEM}
\begin{algorithmic}[1]

\REQUIRE Observed data
$\{(\X_i,y_i,\Z_i)\}_{i=1}^n$;
initial parameter estimates $\thetab^{(0)}$;
number of posterior samples $M$;
maximum EM iterations $T_{\max}$;
convergence tolerance $\epsilon_{\mathrm{tol}}$

\ENSURE Final parameter estimates $\widehat{\thetab}$

\STATE Initialize $t\gets 0$

\REPEAT

    \STATE \textbf{E-step: Posterior sampling}

    \FOR{$i=1,\ldots,n$}

        \STATE Draw posterior samples
        $\{\Thetab_i^{(m,t)}\}_{m=1}^M$
        from
        $p(\Thetab_i\mid y_i,\X_i,\Z_i,\thetab^{(t)})$
        using HMC

        \STATE Compute
        $\rhob_i^{(m,t)}
        =\vecl\{\Pb(\Thetab_i^{(m,t)})\}$
        for $m=1,\ldots,M$

    \ENDFOR

    \STATE \textbf{M-step: Regression parameter updates}

    \STATE Construct
    $\mathbf d_i^{(m,t)}
    =(1,\X_i^\top,
    (\rhob_i^{(m,t)})^\top)^\top$

    \STATE Update regression coefficients
    $\gammab^{(t+1)}
    =(\beta_0^{(t+1)},
    (\betab^{(t+1)})^\top,
    (\alphab^{(t+1)})^\top)^\top$
    using Equation~\eqref{eq:gamma_solu}

    \STATE Update residual variance
    $(\sigma^2)^{(t+1)}$
    using Equation~\eqref{eq:sigma_solu}

    \STATE \textbf{M-step: Network parameter updates}

    \STATE Compute posterior sample means
    $\overline{\Thetab}_i^{(t)}
    =M^{-1}\sum_{m=1}^M
    \Thetab_i^{(m,t)}$

    \STATE Update $\Thetab^{(t+1)}$
    and $\Wb^{(t+1)}$
    using BCO with mini-batch Adam,
    as described in Algorithm~\ref{alg:network_bco}

    \STATE Update $b^{(t+1)}$
    using Adam, conditional on
    $\Thetab^{(t+1)}$ and $\Wb^{(t+1)}$,
    as described in Algorithm~\ref{alg:network_bco}

    \STATE \textbf{Convergence assessment}

    \STATE Evaluate the convergence criterion
    based on changes in parameter estimates
    and the observed log-likelihood

    \STATE Set $t\gets t+1$

\UNTIL{convergence criterion is satisfied
or $t\geq T_{\max}$}

\STATE \textbf{return}
$\widehat{\thetab}\gets\thetab^{(t)}$

\end{algorithmic}
\end{algorithm}

\section{Statistical Inference via Louis' Method}

To quantify uncertainty in the parameter estimates, we employ Louis' method to estimate the observed information matrix in the presence of latent subject-specific precision matrices. Let
\(
\thetab =
\left(
\alphab^\top,
\betab^\top,
\operatorname{vech}(\Thetab)^\top,
\operatorname{vec}(\Wb^\top)^\top,
\beta_0,
\sigma^2,
b
\right)^\top
\)
denote the full parameter vector, and define the complete-data score vector and Hessian matrix for subject $i$ as
\[
\Sb_i(\thetab,\Thetab_i)
=
\nabla_{\thetab}
\log p(y_i,\X_i,\Thetab_i\mid\Z_i,\thetab),\qquad
\Hb_i(\thetab,\Thetab_i)
=
\nabla_{\thetab}^2
\log p(y_i,\X_i,\Thetab_i\mid\Z_i,\thetab).
\]

By Louis' identity, the observed information matrix is expressed as
\begin{align}
\Ib_n(\thetab)
=
-\sum_{i=1}^n
\Big[
&\EE_{\Thetab_i\mid y_i,\X_i,\Z_i,\thetab}
\left\{
\Hb_i(\thetab,\Thetab_i)
\right\}
+
\Var_{\Thetab_i\mid y_i,\X_i,\Z_i,\thetab}
\left\{
\Sb_i(\thetab,\Thetab_i)
\right\}
\Big].
\label{eq:louis_information}
\end{align}

We evaluate Equation~\eqref{eq:louis_information} at the fitted parameter estimate $\widehat{\thetab}$. Given $M$ posterior samples $\{\Thetab_i^{(m)}\}_{m=1}^M$ drawn from $p(\Thetab_i\mid y_i,\X_i,\Z_i,\widehat{\thetab})$, \(\Ib_n(\thetab)\) is approximated by
\begin{align*}
\widehat{\Ib}_n(\widehat{\thetab})
=
-\sum_{i=1}^n
\Bigg[
&\frac{1}{M}
\sum_{m=1}^M
\Hb_i^{(m)}
+
\frac{1}{M}
\sum_{m=1}^M
\left(\Sb_i^{(m)}-\overline{\Sb}_i\right)
\left(\Sb_i^{(m)}-\overline{\Sb}_i\right)^\top
\Bigg],
\end{align*}
where
\[
\Sb_i^{(m)}
=
\Sb_i(\widehat{\thetab},\Thetab_i^{(m)}),
\qquad
\Hb_i^{(m)}
=
\Hb_i(\widehat{\thetab},\Thetab_i^{(m)}),
\qquad
\overline{\Sb}_i
=
\frac{1}{M}
\sum_{m=1}^M\Sb_i^{(m)}.
\]
Under standard maximum likelihood regularity conditions, the inverse observed information matrix provides an asymptotic approximation to the covariance matrix of $\widehat{\thetab}$. Accordingly, a Wald-type $(1-\alpha)$-level confidence interval for parameter component $\thetab_j$ is constructed as
\[
\widehat{\thetab}_j
\pm
z_{1-\alpha/2}
\sqrt{
\left[
\widehat{\Ib}_n(\widehat{\thetab})^{-1}
\right]_{jj}
}.
\]

In finite samples, the Monte Carlo estimate of the observed information matrix may be ill-conditioned or fail to be positive definite, potentially affecting the stability of confidence interval estimation. To address these issues, diagonal scaling can be applied when necessary to account for differences in parameter curvature, followed by eigenvalue regularization to ensure positive definiteness. The regularized information matrix is then inverted, and the resulting covariance estimate is transformed back to the original parameter scale for standard error and confidence interval construction. Detailed derivations and the numerical stabilization procedure are provided in Appendix D.

\section{Computational Implementation}

To address the computational demands of the estimation procedure, WISH-Net is implemented in C++ with a Python interface. The C++ backend handles the computationally intensive operations, including Hamiltonian Monte Carlo sampling and block coordinate optimization of the network parameters. Through \texttt{pybind11}, the C++ implementation is integrated with Python, which provides functionality for convergence monitoring, visualization, and diagnostic assessment. To improve computational efficiency, posterior sampling of subject-specific precision matrices in HMC and mini-batch gradient computation in Adam were parallelized across subjects, with gradient contributions aggregated before each parameter update. The accompanying GitHub repository provides public access to the source code, practical implementation guidance (including initialization and warm-start strategies), and examples of simulation studies and real-data analyses.

\begin{figure}[!htbp]
    \centering
    \includegraphics[width=\textwidth]{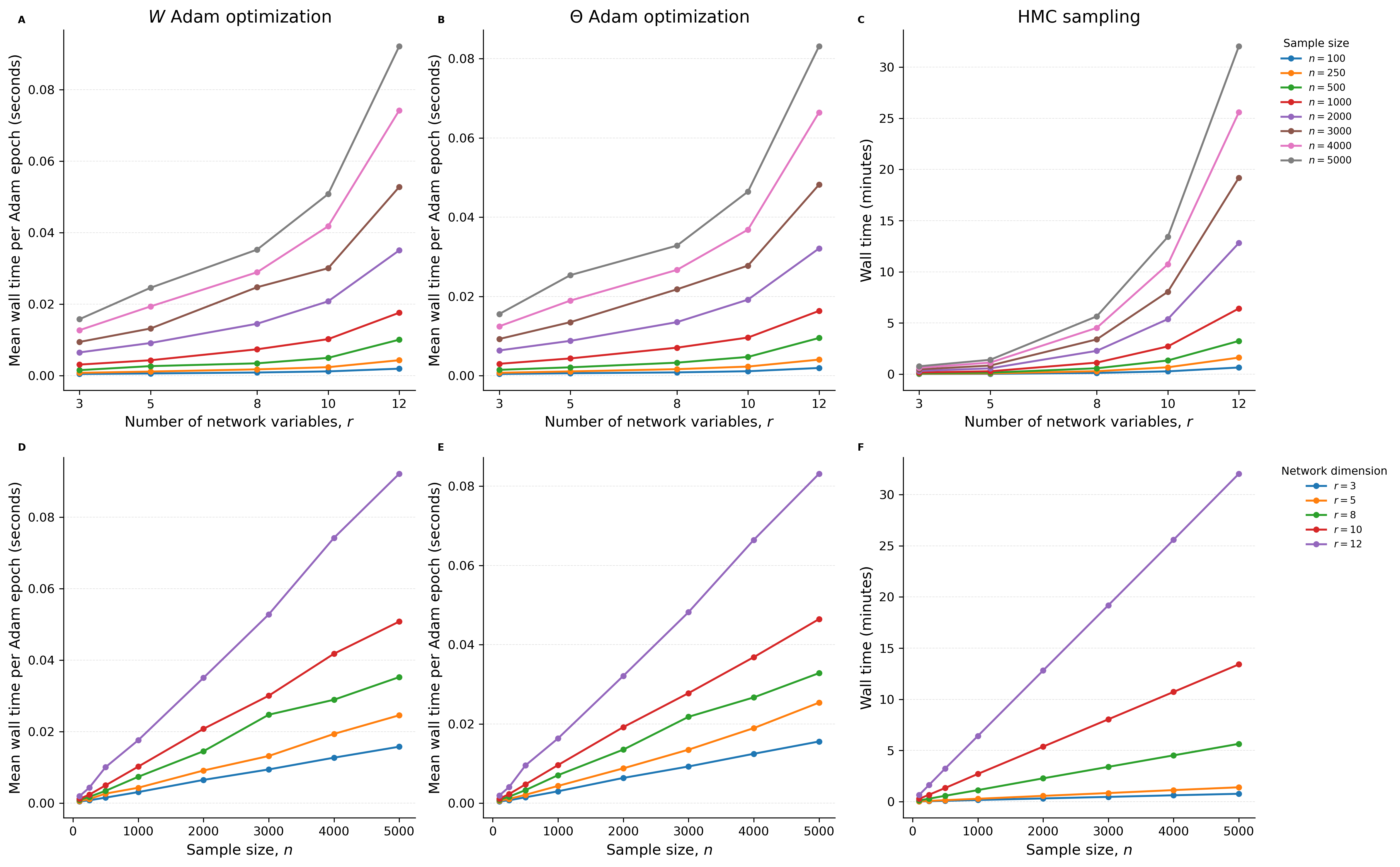}
    \caption{
    Computational scalability of Wish-Net. Wall-clock time for $\Wb$ Adam optimization (A, D), $\Thetab$ Adam optimization (B, E), and HMC sampling (C, F) across increasing network dimension $r$ (A--C) and sample size $n$ (D--F). For the $\Wb$ and $\Thetab$ optimization steps, each point represents the mean wall time for one complete Adam epoch across 100 repetitions. These optimization benchmarks used $M=1000$ HMC samples of the individual-specific precision matrix per subject, with $M$ fixed across all settings. For HMC, wall time is reported in minutes and corresponds to obtaining $M=1000$ retained samples after 500 burn-in iterations. Computations used 10 parallel workers.
    }
    \label{fig:computational_scaling}
\end{figure}

The empirical computational scaling of these components is presented in Figure~\ref{fig:computational_scaling}, with wall-clock time evaluated across varying sample sizes $n$ and network dimensions $r$. For the $\Wb$ and $\Thetab$ optimizers, runtime was measured over one complete Adam epoch using $M=1000$ posterior samples per subject, with results averaged over 100 repetitions. For HMC, runtime was measured for generating $M=1000$ retained posterior samples per subject following 500 burn-in iterations. These benchmarks illustrate how the computational costs of posterior sampling and network parameter optimization scale with sample size and network dimension.

\section{Simulation Studies}

We conducted a simulation study to evaluate the finite-sample performance of the proposed hierarchical graphical regression model under two sample-size settings, $n=3000$ and $n=5000$, with 200 independent simulation replicates generated for each setting. The dimension of the multivariate predictor was fixed at $r=5$, and a single external covariate was included in the precision matrix model to account for individual-specific network heterogeneity. The complete simulation design is summarized in table in Appendix E. Standardization of the external covariates is recommended for numerical stability and interpretability; accordingly, the single covariate in this simulation study was generated from a standard normal distribution. To reflect the assumption that the shared population-level structure dominates individual-specific perturbations, the entries of $\Wb$ were generated with relatively small magnitudes, so that the covariate-dependent perturbations remained modest relative to the baseline precision matrix $\Thetab$, while maintaining numerical stability during parameter estimation.

\begin{figure}[!htbp]
    \centering
    \includegraphics[width=\textwidth]{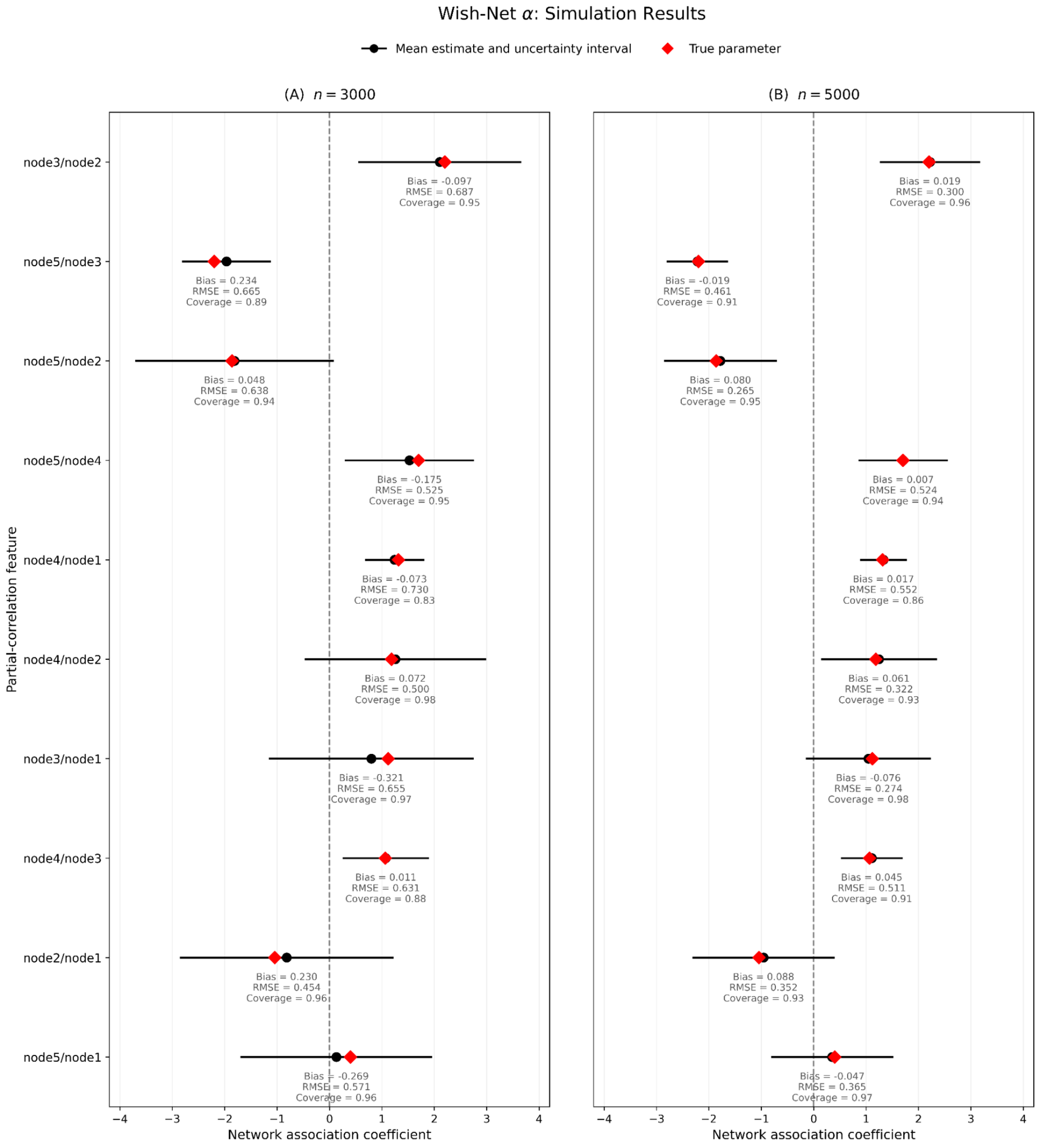}
    \caption{
    Louis-based uncertainty estimation for Wish-Net network association coefficients. Simulation results for sample sizes of (A) (n=3000) and (B) (n=5000), based on 200 simulation replicates per setting. Black circles represent mean parameter estimates, horizontal lines indicate the mean estimates ± 1.96 times the mean Louis-based standard errors, and red diamonds denote the true parameter values. Bias, root mean squared error (RMSE), and empirical coverage probabilities of the simulation-specific 95\% Wald confidence intervals are annotated for each network association coefficient.
    }
    \label{fig:wishnet_alpha_simulation}
\end{figure}

Across 200 simulation replicates, estimation accuracy and uncertainty quantification were evaluated using empirical summaries of parameter estimates and confidence intervals constructed using Louis' method. Figure~\ref{fig:wishnet_alpha_simulation} presents the results for the network–outcome association coefficients, the primary parameters of interest, at sample sizes of $n=3000$ and $n=5000$. In each panel, black circles represent the mean parameter estimates across simulation replicates, horizontal lines indicate uncertainty intervals centered at the mean estimates and constructed using the average Louis-based standard errors under a normal approximation, and red diamonds denote the true parameter values. Bias, root mean squared error (RMSE), and the empirical coverage rate of the simulation-specific Louis-based 95\% confidence intervals are annotated, providing a joint assessment of inferential performance.

As the sample size increased from 3,000 to 5,000, both bias and root mean squared error (RMSE) decreased, indicating improved estimation accuracy. The coverage probabilities of the Louis-based confidence intervals also improved, ranging from 86$\%$ to 98$\%$, suggesting generally satisfactory uncertainty quantification. Overall, these findings demonstrate improvements in both parameter estimation and inferential performance with increasing sample size. The benefits of larger sample sizes are consistent with the complexity of the proposed hierarchical latent variable model, which requires posterior sampling of individual-specific precision matrices and subsequent optimization of the expected complete-data log-likelihood.

\section{Application to HAPO Metabolomics Data}

We applied WISH-Net to maternal fasting metabolite data from the Hyperglycemia and Adverse Pregnancy Outcome (HAPO) Study, comprising 1,580 mother--newborn pairs in the analytic sample. HAPO was a multinational observational study designed to investigate associations between maternal glycemia during pregnancy and adverse pregnancy outcomes \citep{hapo2008}. We focused on a network of five conventional fasting clinical metabolites---lactate, triacylglycerols,
3-hydroxybutyrate, glycerol, and non-esterified fatty acids (NEFA)---representing complementary aspects of maternal lipid and energy metabolism \citep{kadakia2019,herrera2000}. We investigated associations between individual-specific maternal metabolite networks and newborn anthropometric outcomes, including birthweight and the sum of skinfolds (SSF). Maternal body mass index (BMI) and fasting glucose were included as covariates in the hierarchical network model to characterize their effects on metabolite conditional dependence structures.

\begin{figure}[!htbp]
    \centering

    \begin{minipage}{0.8\textwidth}
        \centering
        \includegraphics[width=0.9\textwidth]{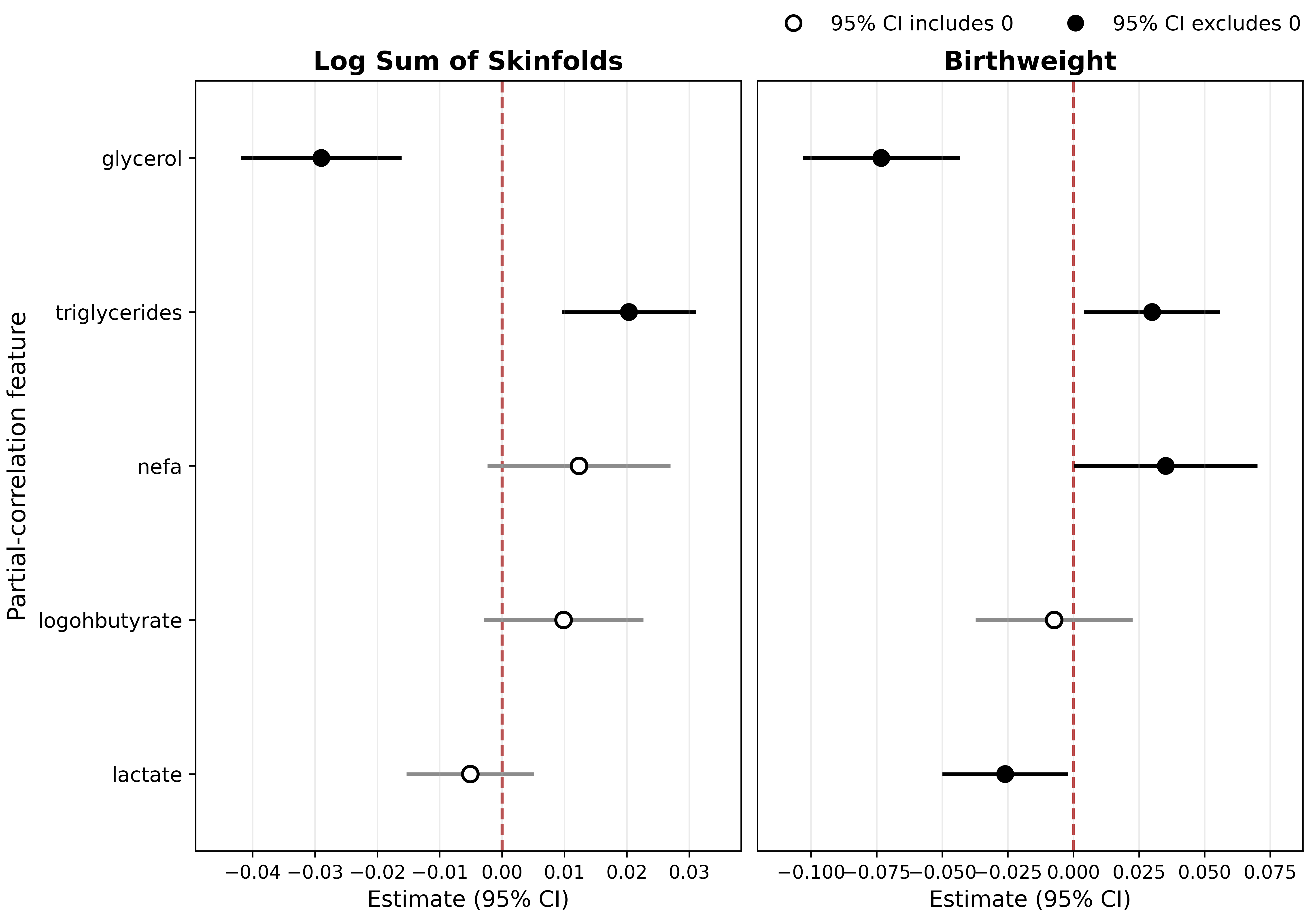}

        \vspace{0.3em}
        \textbf{(a)} Metabolite main-effect coefficients
    \end{minipage}

    \vspace{1.2em}

    \begin{minipage}{0.9\textwidth}
        \centering
        \includegraphics[width=0.9\textwidth]{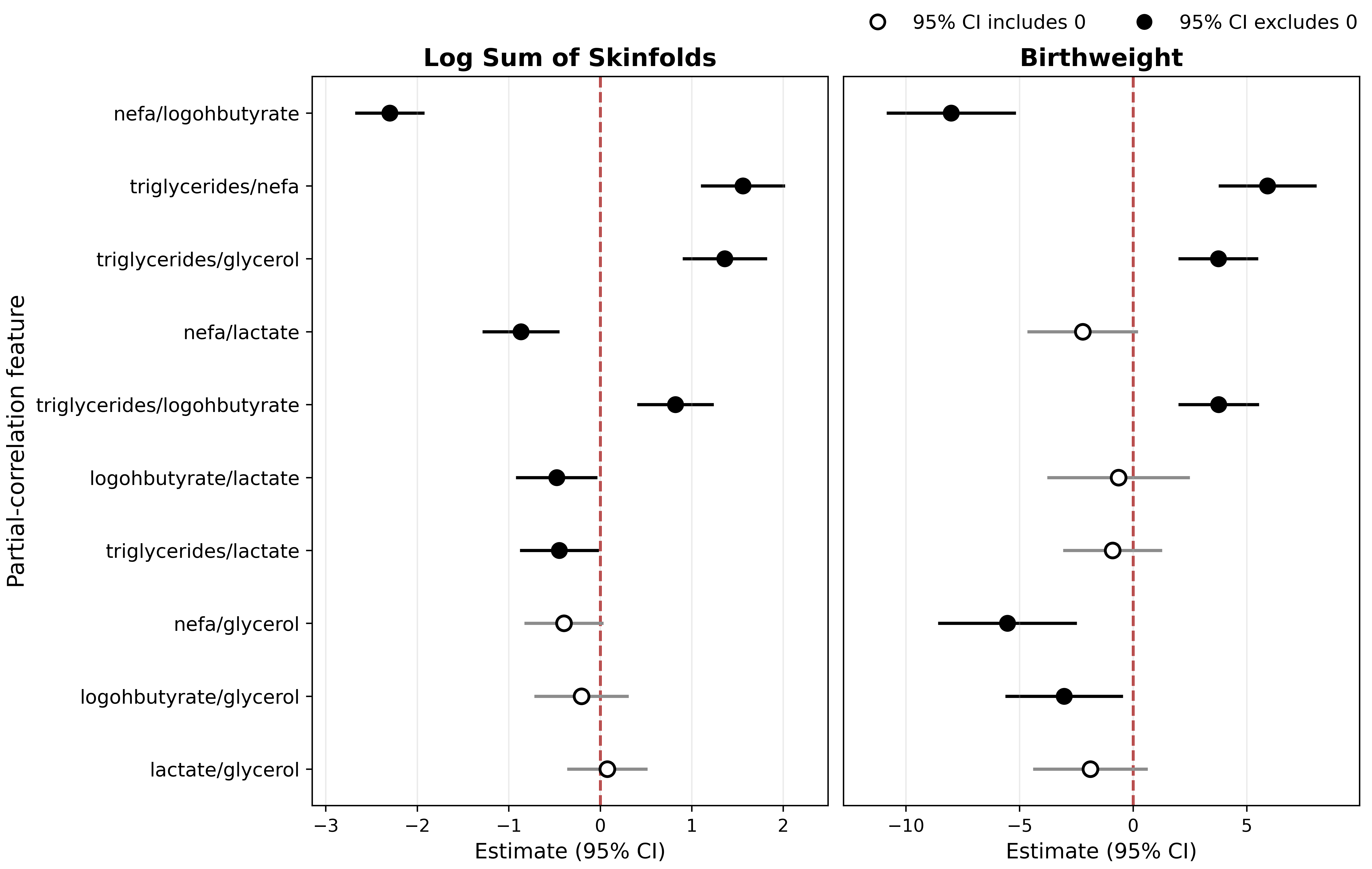}

        \vspace{0.3em}
        \textbf{(b)} Partial-correlation coefficients
    \end{minipage}

    \caption{
    Estimated outcome-model coefficients from the HAPO application.
    Panel (a) shows the metabolite main-effect coefficients, 
    $\hat{\boldsymbol{\beta}}$, for the metabolite-level predictors.
    Panel (b) shows the network coefficients, 
    $\hat{\boldsymbol{\alpha}}$, for the individualized partial-correlation features.
    Point estimates and 95\% confidence intervals are shown for both log sum of skinfolds and birthweight.
    The vertical dashed line indicates zero.
    Filled circles indicate coefficients with 95\% confidence intervals excluding zero, while open circles indicate confidence intervals including zero.
    Partial-correlation features in panel (b) are ordered by the magnitude of the corresponding log sum of skinfolds coefficient, with birthweight coefficients displayed in the same order for comparison.
    }
    \label{fig:hapo_parameter_estimates}
\end{figure}

Descriptive summaries of the five metabolites are provided in Table~\ref{tab:hapo_application_variables}. Estimated metabolite main-effect coefficients and corresponding 95\% confidence intervals for birthweight and log-transformed sum of skinfolds (SSF) are presented in Figure~\ref{fig:hapo_parameter_estimates}(a). Triglycerides and glycerol showed the most consistent significant associations across both outcomes, with positive associations observed for triglycerides. These findings are broadly consistent with previous HAPO metabolomic studies highlighting the relevance of maternal lipid metabolism to newborn anthropometric outcomes \citep{kadakia2019,metabolites2023}.

\begin{table}[!htbp]
\centering
\caption{Summary of neonatal adiposity outcomes and maternal metabolic and glycemic measures.}
\label{tab:hapo_application_variables}
\begin{tabular}{lc}
\hline
Variable & Mean (SD) \\
\hline
\textit{Neonatal outcomes} & \\
Birthweight (kg) & 3.4 (0.5) \\
Sum of skinfolds (mm) & 12.5 (2.7) \\
\hline
\textit{Maternal metabolic measures} & \\
Glycerol (mmol/L) & 0.9 (0.3) \\
Lactate (mmol/L) & 1.8 (0.7) \\
Log-transformed 3-hydroxybutyrate (log mmol/L) & 3.8 (0.7) \\
Non-esterified fatty acids (NEFA, mmol/L) & 0.3 (0.1) \\
Triglycerides (mg/dL) & 185.6 (65.1) \\
\hline
\textit{Covariates for precision-matrix heterogeneity} & \\
Maternal BMI at oral glucose tolerance test (kg/m$^2$) & 28.2 (5.4) \\
Fasting plasma glucose (mg/dL) & 81.6 (6.8) \\
\hline
\end{tabular}
\end{table}

\begin{figure}[!htbp]
    \centering

    \begin{minipage}{0.7\textwidth}
        \centering
        \includegraphics[width=\textwidth]{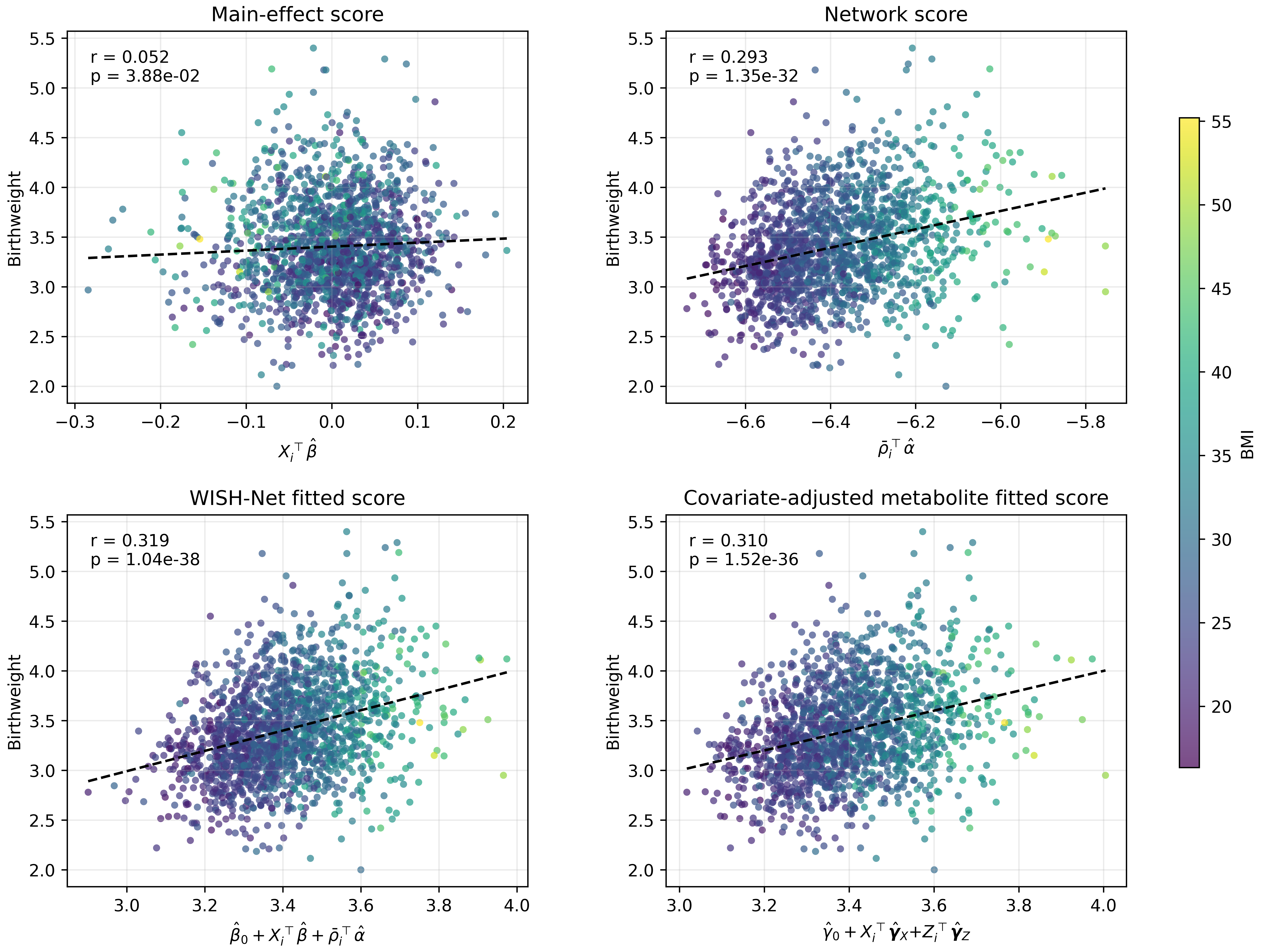}

        \vspace{0.3em}
        \textbf{(a)} Birthweight
    \end{minipage}

    \vspace{1.2em}

    \begin{minipage}{0.7\textwidth}
        \centering
        \includegraphics[width=\textwidth]{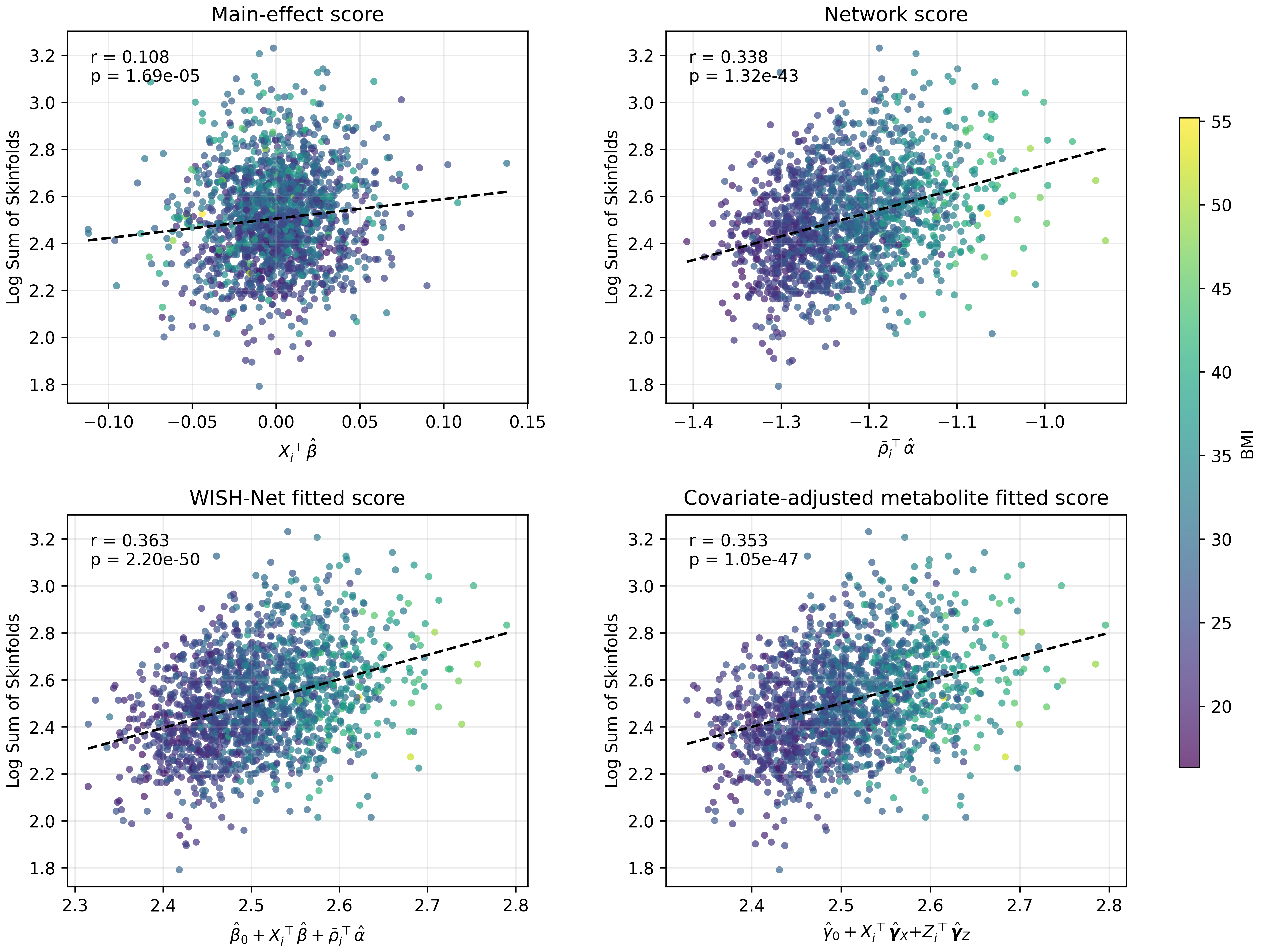}

        \vspace{0.3em}
        \textbf{(b)} Log sum of skinfolds
    \end{minipage}

    \caption{
    Associations between fitted score components and neonatal outcomes in the HAPO application.
    Panel (a) shows birthweight, and panel (b) shows log sum of skinfolds.
    For each outcome, we compare the metabolite main-effect score, network score, WISH-Net fitted score, and covariate-adjusted metabolite fitted score.
    The covariate-adjusted metabolite fitted score was obtained from a conventional linear regression model including metabolite levels, maternal BMI, and fasting glucose, but excluding partial-correlation features.
    Points are colored by maternal BMI.
    }
    \label{fig:score_components}
\end{figure}

Of primary interest are the network association coefficients $\alphab$, which quantify associations between individual-specific metabolite partial correlations and newborn outcomes. As shown in Figure~\ref{fig:hapo_parameter_estimates}(b), the most prominent associations across birthweight and log SSF involved lipid- and ketone-related metabolite pairs. In particular, the partial correlation between NEFA and 3-hydroxybutyrate showed a strong association with both outcomes, while triglyceride-related pairs involving NEFA, glycerol, and 3-hydroxybutyrate also exhibited consistent associations. These metabolite pairs reflect interconnected pathways of maternal lipid metabolism, fatty-acid mobilization, and ketone production \citep{herrera2000, herrera2014}. Notably, these findings are consistent with previous HAPO metabolite-network analyses identifying these metabolites within network communities associated with newborn birthweight and adiposity \citep{kadakia2019,metabolites2023}.

To assess the contribution of individual-specific network features to the outcomes, we constructed network scores using posterior samples from $p(\Thetab_i\mid\X_i,\Z_i;\widehat{\thetab})$, without conditioning on the observed outcomes. This ensures that the reconstructed network features depend on metabolite concentrations and maternal covariates rather than the corresponding outcome measurements. Figure~\ref{fig:score_components} compares the metabolite main-effect score, network score, and full WISH-Net fitted score, together with a covariate-adjusted fitted score from a conventional linear regression model excluding network features. For birthweight, the correlations with the observed outcome were $r=0.052$, $0.293$, and $0.319$ for the metabolite main-effect, network, and full WISH-Net scores, respectively, compared with $r=0.310$ for the conventional model. Similar patterns were observed for log SSF, with corresponding correlations of $0.108$, $0.338$, $0.363$, and $0.353$. The stronger associations of the network scores relative to the metabolite main-effect scores suggest that individual-specific metabolite dependence patterns capture important outcome-related variation beyond that represented by metabolite levels alone. The full WISH-Net scores also exhibited slightly stronger correlations than the covariate-adjusted conventional model, highlighting the potential value of incorporating individual-specific metabolite dependence structures when studying newborn anthropometric outcomes.

\section{Discussion}

We proposed WISH-Net, a hierarchical modeling framework for relating individual-specific conditional dependence structures to continuous outcomes while allowing network heterogeneity to depend on subject-level covariates. Individual-specific precision matrices and their corresponding partial correlations are latent quantities that must be inferred from observed data. WISH-Net models these precision matrices through a covariate-dependent Wishart distribution that combines a shared population-level structure with subject-specific perturbations, enabling information sharing across subjects while capturing network heterogeneity. The outcome model incorporates both feature-level effects and individual-specific partial correlations, allowing network–outcome associations to be evaluated beyond individual feature effects. Estimation is performed using a Monte Carlo EM algorithm that integrates HMC sampling of latent precision matrices with optimization of regression and network parameters. 

Simulation studies demonstrated favorable finite-sample performance under the settings considered, with improvements in estimation accuracy and inferential performance as the sample size increased. The proposed estimation procedure effectively recovered the underlying model parameters, while Louis' method provided a framework for uncertainty quantification in the presence of latent subject-specific networks. Computational experiments further characterized the scaling behavior of the estimation procedure with respect to sample size and network dimension.

The HAPO application demonstrated the utility of WISH-Net for investigating heterogeneity in maternal metabolite networks and its associations with newborn outcomes. By incorporating maternal BMI and fasting glucose into the covariate-dependent Wishart model, WISH-Net captured variation in individual-specific metabolite conditional dependence structures across maternal metabolic profiles. Several network features exhibited associations with newborn birthweight and adiposity, while network-based scores showed stronger correlations with these outcomes than metabolite main-effect scores alone. These findings highlight the potential importance of individual-specific metabolite dependence patterns in understanding maternal metabolic influences on newborn growth and adiposity.

Several directions for future research warrant consideration. First, WISH-Net is designed to investigate how external covariates characterize heterogeneity in individual-specific network structures and how these network features are associated with outcomes. Extensions could accommodate alternative scientific questions by incorporating external covariates and potential confounders directly into the outcome regression, allowing their associations with the outcome to be examined alongside network effects. Second, the current framework focuses on continuous outcomes, and extensions to binary and other outcome types would broaden its applicability.

Third, the computational demands of posterior sampling and parameter optimization currently make WISH-Net more suitable for relatively low-dimensional networks. In particular, sampling high-dimensional subject-specific precision matrices and estimating the corresponding network parameters can become computationally intensive. Future work could improve scalability by introducing sparsity into the network structure and regularization of the network--outcome association coefficients, particularly in settings where the underlying networks are expected to be sparse. Finally, extending the framework to characterize individual-specific network communities and their associations with outcomes could provide a complementary perspective on how coordinated groups of features contribute to outcome heterogeneity.

Overall, WISH-Net provides a unified framework for inferring heterogeneous latent networks, identifying their associations with outcomes, and quantifying uncertainty in parameter estimates. By integrating individual-specific network inference with outcome association analysis, WISH-Net offers a novel approach to understanding the role of heterogeneous dependence structures in complex biomedical data.

\section*{Acknowledgments}

This work was supported by the National Library of Medicine of the National Institutes of Health (grant number 1R01LM013444-01).

\section*{Data Availability Statement}

The data from the Hyperglycemia and Adverse Pregnancy Outcome (HAPO) study are available upon reasonable request, subject to applicable data access restrictions.

\FloatBarrier


\bibliographystyle{apalike2}
\bibliography{references}


\section*{Supplementary Material}

Supplementary appendices are available with this paper. The source code implementing WISH-Net is publicly available at \url{https://github.com/YuemingLiu1011/wish-net}.

\section*{Appendix A: Likelihood Derivations and Numerical Evaluation}

\subsection*{Closed-form Marginal Distribution of \texorpdfstring{$X_i$}{Xi} and Stable Evaluation of the Observed Likelihood}

For subject $i$, define
\[
\mathbf{S}_i
=
\Thetab+\vechinv(\W\Z_i),
\qquad
\mathbf{V}_i
=
\frac{1}{b}\mathbf{S}_i.
\]
Under the model,
\[
\Thetab_i\mid\Z_i, \thetab
\sim
\operatorname{Wishart}_r(\mathbf{V}_i,b),
\qquad
\X_i\mid\Thetab_i
\sim
N_r(\mathbf{0},\Thetab_i^{-1}).
\]

The corresponding densities are
\begin{align*}
p(\Thetab_i\mid\Z_i, \thetab)
&=
\frac{
|\Thetab_i|^{(b-r-1)/2}
\exp\left\{
-\frac{1}{2}
\operatorname{tr}
\left(
\mathbf{V}_i^{-1}\Thetab_i
\right)
\right\}
}{
2^{br/2}
|\mathbf{V}_i|^{b/2}
\Gamma_r(b/2)
},
\\
p(\X_i\mid\Thetab_i)
&=
(2\pi)^{-r/2}
|\Thetab_i|^{1/2}
\exp\left\{
-\frac{1}{2}
\X_i^\top\Thetab_i\X_i
\right\}.
\end{align*}

Using
\[
\X_i^\top\Thetab_i\X_i
=
\operatorname{tr}
\left(
\X_i\X_i^\top\Thetab_i
\right),
\]
their product can be written as
\begin{align*}
p(\X_i\mid\Thetab_i)
p(\Thetab_i\mid\Z_i, \thetab)
\propto
|\Thetab_i|^{(b-r)/2}
\exp\left[
-\frac{1}{2}
\operatorname{tr}
\left\{
\left(
\mathbf{V}_i^{-1}
+
\X_i\X_i^\top
\right)
\Thetab_i
\right\}
\right].
\end{align*}

This is the kernel of a Wishart distribution with $b+1$ degrees of freedom. Therefore,
\[
\Thetab_i\mid\X_i,\Z_i
\sim
\operatorname{Wishart}_r
\left(
\left[
\mathbf{V}_i^{-1}
+
\X_i\X_i^\top
\right]^{-1},
\,b+1
\right).
\]

Additionally, integrating $\Thetab_i$ out gives $p(\X_i\mid\Z_i)$:
\begin{align*}
p(\X_i\mid\Z_i, \thetab)
&=
\int
p(\X_i\mid\Thetab_i)
p(\Thetab_i\mid\Z_i, \thetab)
\,\ud\Thetab_i
\\
&=
\frac{
\Gamma_r\left((b+1)/2\right)
}{
\Gamma_r(b/2)\pi^{r/2}
}
|\mathbf{V}_i|^{-b/2}
\left|
\mathbf{V}_i^{-1}
+
\X_i\X_i^\top
\right|^{-(b+1)/2}.
\end{align*}

Thus, the subject-specific observed likelihood can be decomposed as
\begin{align*}
p(\X_i,y_i\mid\Z_i,\thetab)
&=
p(\X_i\mid\Z_i,\thetab)
\EE_{\Thetab_i\mid\X_i,\Z_i,\thetab}
\left[
p(y_i\mid\X_i,\Thetab_i,\thetab)
\right].
\end{align*}

Given Monte Carlo draws
\[
\widetilde{\Thetab}_i^{(l)}
\sim
p(\Thetab_i\mid\X_i,\Z_i,\thetab),
\qquad
l=1,\ldots,L,
\]
the contribution of subject $i$ to the observed log-likelihood is approximated by
\begin{align*}
\log p(\X_i,y_i\mid\Z_i,\thetab)
&\approx
\log p(\X_i\mid\Z_i,\thetab)
\\
&\quad+
\log
\left\{
\frac{1}{L}
\sum_{l=1}^L
p\left(
y_i\mid
\X_i,
\widetilde{\Thetab}_i^{(l)},
\thetab
\right)
\right\}.
\end{align*}

For implementation, the second term is evaluated using the log-sum-exp identity,
\[
\log
\left(
\frac{1}{L}
\sum_{l=1}^L e^{a_l}
\right)
=
\operatorname{logsumexp}(a_1,\ldots,a_L)
-
\log L,
\]
where
\[
a_l
=
\log
p\left(
y_i\mid
\X_i,
\widetilde{\Thetab}_i^{(l)},
\thetab
\right).
\]
This decomposition evaluates the $\X_i$ contribution analytically and reserves Monte Carlo integration only for the remaining outcome component.

\section*{Appendix B: Hamiltonian Monte Carlo Sampling: Gradient Derivations and Implementation}

\subsection{Cholesky Reparameterization and Transformed Posterior Distribution}

To ensure positive definiteness of the subject-specific precision matrices $\Thetab_i$ throughout MCMC sampling, we employ a Cholesky-based reparameterization that transforms the constrained sampling problem on the space of positive-definite matrices into an unconstrained Euclidean space. Posterior sampling is then performed using the corresponding transformed posterior density. For each subject $i$, the posterior distribution is supported on $\Thetab_i \in \mathbb{S}_{++}^r$. We first represent $\Thetab_i$ via its half-vectorization $\tilde{\vl_i} = \vech(\Thetab_i)$, then reparameterize further using $\vl_i = \mathcal{G}^{-1}(\tilde{\vl_i})$. Since $\mathcal{G}$ is bijective and differentiable, by the change of variables, we have
\begin{align*}
p\left(\vl_i \mid y_i, \X_i, \Z_i, \thetab\right) 
=
p\left(\tilde{\vl_i} \mid y_i, \X_i, \Z_i, \thetab\right) \left| \det J_{\mathcal{G}}(\vl_i) \right|.
\end{align*}
To compute the Jacobian determinant $|J_{\mathcal{G}}(\vl)|$, we apply the chain rule
\begin{align*}
J_\mathcal{G}(\vl) = \frac{\partial \mathcal{G}(\vl)}{\partial \vecld(L(\vl))} \frac{\partial \vecld(L(\vl))}{\partial \vl},
\end{align*}
where 
\begin{align*}
\vecld(L(\vl)) :=
\begin{bmatrix}
L(\vl)_{1,1},\,
L(\vl)_{2,1},\,
L(\vl)_{2,2},\,
\dots,\,
L(\vl)_{r,r}
\end{bmatrix}^\top \in \mathbb{R}^{p} , 
\end{align*}
and $p = r(r+1)/2$. Since $\mathcal{G}(\vl)$ is formed by stacking the lower–triangular entries of $L(\vl)L(\vl)^\top$ (including the diagonal), its components are indexed in lower–triangular order to preserve correspondence with the underlying matrix entries. Specifically,
$$
\mathcal{G}(\vl) :=
\begin{bmatrix}
\mathcal{G}(\vl)_{1,1},\,
\mathcal{G}(\vl)_{2,1},\,
\mathcal{G}(\vl)_{2,2},\,
\dots,\,
\mathcal{G}(\vl)_{r,r}
\end{bmatrix}^\top \in \mathbb{R}^{p}.
$$
$L(\vl)$ is constructed from $\vl$ via $\vecld^{-1}(\vl)$ (with diagonal entries subsequently transformed by $\mathrm{softplus}$), the vector $\vl$ is also indexed in lower–triangular order to preserve the correspondence with the matrix entries:
$$
{\vl} := 
\begin{bmatrix}
\vl_{1, 1}, \vl_{2, 1}, \vl_{2, 2}, \dots \vl_{r, r}
\end{bmatrix}\in \mathbb{R}^{p}.
$$
For all valid index pairs $(u,v)$, where $1 \le v\le u \le r$, we have
$$
\mathcal{G}(L(\vl))_{u, v} = \sum_{j = 1}^{\min (u, v)} L(\vl)_{u, j} L(\vl)_{v, j} = \sum_{j = 1}^v L(\vl)_{u, j} L(\vl)_{v, j}.
$$
The diagonal entries are $\frac{\partial\mathcal{G}(L(\vl))_{u, v}}{\partial L(\vl)_{u, v}}$, and all the upper diagonal entries of $\frac{\partial \mathcal{G}(L(\vl))}{\partial \vecld(L(\vl))}$ are 0. Additionally, only under the following circumstance, $\frac{\partial \mathcal{G}(L(\vl))}{\partial \vecld(L(\vl))}$ will have non-zero entries:

\begin{enumerate}
\item For $k = 1, \dots, r$, $b \le k$
\begin{align*}
{\frac{\partial\mathcal{G}(L(\vl))_{k, k}}{\partial L(\vl)_{k, b}} = \frac{\partial}{\partial L(\vl)_{k, b}} \sum_{j= 1}^{k} L(\vl)_{k, j}^2 = 2L(\vl)_{k, b}}.
\end{align*}
\item For $1 \le v < u < r$, $b < v$
\begin{align*}
{\frac{\partial\mathcal{G}(L(\vl))_{u, v}}{\partial L(\vl)_{u, b}} = \frac{\partial}{\partial L(\vl)_{u, b}} \sum_{j= 1}^{v} L(\vl)_{u, j} L(\vl)_{v, j} = L(\vl)_{v, b},} \quad
{\frac{\partial\mathcal{G}(L(\vl))_{u, v}}{\partial L(\vl)_{v, b}} = \frac{\partial}{\partial L(\vl)_{v, b}} \sum_{j= 1}^{v} L(\vl)_{u, j} L(\vl)_{v, j} = L(\vl)_{u, b}}.
\end{align*}
\end{enumerate}

For $1 \le k \le r$, $L_{k, k}$ occurs $r - k + 1$ times on the diagonal. Consequently, the determinant of the Jacobian is given by 
\begin{align*}
\left|\frac{\partial \mathcal{G}(L(\vl))}{\partial \vecld(L(\vl))}\right| = 2^r \prod_{k = 1}^r L(\vl)_{k, k}^{r - k + 1}    .
\end{align*}
Next, we derive the determinant for $\frac{\partial \vecld(L(\vl))}{\partial \vl}$. Note that the mapping $L$ only apply $\text{softplus}$ on diagonal elements of $\vech^{-1}(\vl)$, while other elements remain the same, as a result, we have
\begin{align*}
|J_{\mathcal{G}}(\vl)| = 2^r \prod_{k = 1}^r \frac{1}{1 + \exp\left(-(\vecld^{-1}(\vl))_{k, k}\right)} \cdot L(\vl)_{k, k}^{r - k + 1}  .
\end{align*}
The transformed posterior distribution is
\begin{align*}
\log p\left(\vl_i \mid y_i, \X_i, \Z_i, \thetab\right)
&=
-\frac{1}{2\sigma^{2}} \left(y_i - \beta_0 - \left(\betab\right)^\top \X_i - \left(\alphab\right)^\top \vecl \left(\Pb(\vech^{-1}(\mathcal{G}(\vl_i)))\right)\right)^2
\\& \quad +\frac{1}{2} \log \det \vech^{-1} \mathcal{G}(\vl_i) 
-
\frac{1}{2}\X_i^\top \vech^{-1}\left(\mathcal{G}(\vl_i)\right) \X_i
\\& \quad +\frac{b - r - 1}{2} \log \det \vech^{-1} \mathcal{G}(\vl_i) 
-\frac{b}{2}\tr \left(\left(\Thetab + \vech^{-1} \left(\W \Z_i\right)\right)^{-1}\vech^{-1}\left(\mathcal{G}(\vl_i)\right)\right)
\\& \quad 
- \sum_{k = 1}^r \log \left(1 +\exp\left(-(\vecld^{-1}(\vl_i))_{k, k}\right) \right)
+ \sum_{k = 1}^r (r - k + 1) \log L(\vl_i)_{k, k}
\\& \quad +
\text{const}.
\end{align*}

\subsection{Analytical Gradient of the Log-Posterior Density}

Hamiltonian Monte Carlo (HMC) sampling requires evaluation of the gradient of the log-posterior density with respect to the unconstrained parameters. We therefore derive the analytical gradient of the transformed log-posterior density, which is used to construct the Hamiltonian dynamics and perform leapfrog updates in the HMC algorithm. Let $\boldsymbol{\ell}$ denote the unconstrained parameter vector and $\mathbf p$ its auxiliary momentum. The Hamiltonian is defined as
\[
H(\boldsymbol{\ell},\mathbf p)
=
-\log \pi(\boldsymbol{\ell})
+
\frac{1}{2}\mathbf p^\top\mathbf M^{-1}\mathbf p,
\]
up to an additive constant, where $\pi(\boldsymbol{\ell})$ denotes the transformed posterior density and $\mathbf M$ is the mass matrix. The corresponding Hamiltonian dynamics satisfy
\[
\frac{d\boldsymbol{\ell}}{dt}
=
\mathbf M^{-1}\mathbf p,
\qquad
\frac{d\mathbf p}{dt}
=
\nabla_{\boldsymbol{\ell}}
\log\pi(\boldsymbol{\ell}).
\]

In the following, we provide a detailed derivation of the gradient of the transformed log-posterior density with respect to the unconstrained parameter vector. For notational simplicity, we suppress the subject index $i$ throughout the following derivations. Let
\[
\begin{aligned}
\Thetab &= \vech^{-1}\!\left(\mathcal{G}(\vl)\right),\qquad
\Ab &= \Thetab_0+\vech^{-1}(\Wb\Z),\qquad
\rhob &= \vecl\!\left(\Pb(\Thetab)\right),\qquad
\Jb &= \frac{\partial\mathcal{G}(\vl)}{\partial\vl},
\end{aligned}
\]
where $\Thetab_0$ denotes the population-level precision matrix.
\begin{align*}
\nabla_{\vl}
\log p(\vl\mid y,\X,\Z,\thetab)
={}&
\frac{1}{\sigma^2}
\left(
y-\beta_0-\betab^\top\X-\alphab^\top\rhob
\right)
\Jb^\top
\left(
\frac{\partial\rhob}
     {\partial\mathcal{G}(\vl)}
\right)^\top
\alphab
\\[4pt]
&+
\frac{b-r}{2}
\Jb^\top
\nabla_{\mathcal{G}(\vl)}
\log\det\Thetab_{\mathrm{latent}}
\\[4pt]
&-
\frac{1}{2}
\Jb^\top
\nabla_{\mathcal{G}(\vl)}
\left(
\X^\top\Thetab_{\mathrm{latent}}\X
\right)
\\[4pt]
&-
\frac{b}{2}
\Jb^\top
\nabla_{\mathcal{G}(\vl)}
\tr\left(
\Ab^{-1}\Thetab_{\mathrm{latent}}
\right)
\\[4pt]
&-
\nabla_{\vl}
\left[
\sum_{k=1}^r
\log\left(
1+\exp\left\{
-(\vecld^{-1}(\vl))_{kk}
\right\}
\right)
\right]
\\[4pt]
&+
\nabla_{\vl}
\left[
\sum_{k=1}^r
(r-k+1)\log L(\vl)_{kk}
\right].
\end{align*}
The Jacobian $\Jb=\frac{\partial\mathcal G(\vl)}{\partial\vl}$ has been derived in the preceding subsection. Using the notation introduced above, we now derive the individual gradient components of the transformed log-posterior density. Throughout, we consider lower-triangular index pairs $(u,v)$ satisfying $1\leq v\leq u\leq r$.

\subsubsection{Jacobian of the Partial-Correlation Transformation}
Recall that
\[
\rhob=\vecl\left(\Pb(\Thetab)\right)
\in\RR^q,
\qquad q=\frac{r(r-1)}{2},
\]
where
\[
P_{uv}(\Thetab)
=
-\frac{\Theta_{uv}}
{\sqrt{\Theta_{uu}\Theta_{vv}}},
\qquad 1\leq v<u\leq r.
\]
The Jacobian
\[
\frac{\partial\rhob}{\partial\mathcal G(\vl)}
\in\RR^{q\times p},
\qquad p=\frac{r(r+1)}{2},
\]
has three types of nonzero entries:
\begin{align*}
\frac{\partial P_{uv}}{\partial\Theta_{uv}}
=
-\frac{1}{\sqrt{\Theta_{uu}\Theta_{vv}}},
\qquad
\frac{\partial P_{uv}}{\partial\Theta_{uu}}
=
\frac{\Theta_{uv}}
{2\Theta_{uu}^{3/2}\Theta_{vv}^{1/2}},
\qquad
\frac{\partial P_{uv}}{\partial\Theta_{vv}}
=
\frac{\Theta_{uv}}
{2\Theta_{uu}^{1/2}\Theta_{vv}^{3/2}},
\end{align*}
for $1\leq v<u\leq r$.
All remaining entries of the Jacobian are zero.

\subsubsection{Gradient of the Log-Determinant Term}

The matrix gradient of the log-determinant is
\[
\nabla_{\Thetab}\log\det\Thetab
=
\Thetab^{-1}.
\]

Accounting for the symmetric reconstruction $\Thetab=\vech^{-1}(\mathcal G(\vl))$, the corresponding column gradient with respect to $\mathcal G(\vl)$ has entries
\[
\frac{\partial\log\det\Thetab}
{\partial\Theta_{uv}}
=
\begin{cases}
(\Thetab^{-1})_{uu}, & u=v,\\[4pt]
2(\Thetab^{-1})_{uv}, & u>v.
\end{cases}
\]

\subsubsection{Gradient of the Gaussian Quadratic Term}

For the Gaussian quadratic form,
\[
\nabla_{\Thetab}
\left(\X^\top\Thetab\X\right)
=
\X\X^\top.
\]

Consequently, the gradient with respect to
$\mathcal G(\vl)$ has entries
\[
\frac{\partial(\X^\top\Thetab\X)}
{\partial\Theta_{uv}}
=
\begin{cases}
X_u^2, & u=v,\\[4pt]
2X_uX_v, & u>v.
\end{cases}
\]

\subsubsection{Gradient of the Wishart Trace Term}

Recall that $\Ab=\Thetab_0+\vech^{-1}(\Wb\Z)$ is fixed with respect to the latent precision matrix $\Thetab$. The matrix gradient is
\[
\nabla_{\Thetab}
\tr(\Ab^{-1}\Thetab)
=
\Ab^{-1},
\]
where $\Ab^{-1}$ is symmetric. Thus, the corresponding gradient with respect
to $\mathcal G(\vl)$ has entries
\[
\frac{\partial\tr(\Ab^{-1}\Thetab)}
{\partial\Theta_{uv}}
=
\begin{cases}
(\Ab^{-1})_{uu}, & u=v,\\[4pt]
2(\Ab^{-1})_{uv}, & u>v.
\end{cases}
\]

\subsubsection{Gradients of the Transformation Jacobian Terms}

The log-Jacobian contribution from the softplus transformation is
\[
h_1(\vl)
=
-\sum_{k=1}^r
\log\left(1+\exp(-\ell_{kk})\right),
\]
where $\ell_{kk}$ denotes the diagonal coordinate of the unconstrained parameter vector $\vl$. Its gradient has entries
\[
\frac{\partial h_1(\vl)}{\partial\ell_{uv}}
=
\begin{cases}
\displaystyle
\frac{1}{1+\exp(\ell_{uu})},
& u=v,\\[8pt]
0, & u>v.
\end{cases}
\]

The remaining log-Jacobian contribution from the Cholesky transformation is
\[
h_2(\vl)
=
\sum_{k=1}^r
(r-k+1)\log L(\vl)_{kk},
\]
where the diagonal entries of $L(\vl)$ are defined through the softplus transformation,
\[
L(\vl)_{kk}
=
\log\left(1+\exp(\ell_{kk})\right).
\]

Applying the chain rule yields
\begin{align*}
\frac{\partial h_2(\vl)}{\partial\ell_{kk}}
&=
\frac{r-k+1}{L(\vl)_{kk}}
\frac{\partial L(\vl)_{kk}}
{\partial\ell_{kk}}
\\[4pt]
&=
\frac{r-k+1}
{\log(1+\exp(\ell_{kk}))}
\frac{1}{1+\exp(-\ell_{kk})}.
\end{align*}

Therefore,
\[
\frac{\partial h_2(\vl)}{\partial\ell_{uv}}
=
\begin{cases}
\displaystyle
\frac{r-u+1}
{\log(1+\exp(\ell_{uu}))}
\frac{1}{1+\exp(-\ell_{uu})},
& u=v,\\[10pt]
0, & u>v.
\end{cases}
\]

\subsection{Hamiltonian Monte Carlo Sampling Procedure}

Given the transformed posterior density $\pi(\vl)$ and its analytical gradient derived in the preceding subsection, we employ HMC to generate posterior samples of the unconstrained parameter vector $\vl$. At each iteration, an auxiliary momentum vector
$\mathbf p$ is independently drawn from $N(\mathbf 0,\mathbf M)$, where $\mathbf M$ is a positive-definite mass matrix. Starting from the current state $(\vl,\mathbf p)$, the Hamiltonian dynamics are approximated using the leapfrog integrator. For step size $\epsilon$ and $K$ leapfrog steps, each integration step consists of
\begin{align*}
\mathbf p_{k+\frac12}
&=
\mathbf p_k
+
\frac{\epsilon}{2}
\nabla_{\vl}\log\pi(\vl_k),
\\[4pt]
\vl_{k+1}
&=
\vl_k
+
\epsilon\mathbf M^{-1}
\mathbf p_{k+\frac12},
\\[4pt]
\mathbf p_{k+1}
&=
\mathbf p_{k+\frac12}
+
\frac{\epsilon}{2}
\nabla_{\vl}\log\pi(\vl_{k+1}),
\end{align*}
for $k=0,\ldots,K-1$. The resulting proposal $(\vl^*,\mathbf p^*)$ is accepted with probability
\begin{align*}
a
=
\min\left\{
1,\,
\exp\left[
H(\vl,\mathbf p)
-
H(\vl^*,\mathbf p^*)
\right]
\right\}.
\end{align*}
If rejected, the current position $\vl$ is retained. After discarding the burn-in iterations, the retained samples are transformed back to the space of positive-definite matrices through
\[
\Thetab^{(m)}
=
L(\vl^{(m)})
L(\vl^{(m)})^\top,
\qquad m=1,\ldots,M.
\]
This reparameterization ensures that every sampled precision matrix is positive definite. The complete sampling procedure is summarized in Algorithm~\ref{alg:hmc_sampling}.

\begin{algorithm}[t]
\caption{HMC Sampling of Individual-Specific Precision Matrices}
\label{alg:hmc_sampling}
\small
\begin{algorithmic}[1]

\REQUIRE Observed data $(y,\X,\Z)$;
current model parameters $\thetab$;
initial unconstrained state $\vl^{(0)}$;
step size $\epsilon$;
number of leapfrog steps $K$;
mass matrix $\mathbf M$;
burn-in iterations $M_0$;
number of retained samples $M$

\ENSURE Posterior samples
$\{\Thetab^{(m)}\}_{m=1}^M$

\FOR{$s=1,\ldots,M_0+M$}

    \STATE Set current position
    $\vl\gets\vl^{(s-1)}$

    \STATE Sample momentum
    $\mathbf p\sim N(\mathbf 0,\mathbf M)$

    \STATE Initialize proposal
    $(\vl^*,\mathbf p^*)\gets(\vl,\mathbf p)$

    \STATE \textbf{Leapfrog integration}

    \FOR{$k=1,\ldots,K$}

        \STATE
        $\mathbf p^*
        \gets
        \mathbf p^*
        +\frac{\epsilon}{2}
        \nabla_{\vl}\log\pi(\vl^*)$

        \STATE
        $\vl^*
        \gets
        \vl^*
        +\epsilon\mathbf M^{-1}\mathbf p^*$

        \STATE
        $\mathbf p^*
        \gets
        \mathbf p^*
        +\frac{\epsilon}{2}
        \nabla_{\vl}\log\pi(\vl^*)$

    \ENDFOR

    \STATE \textbf{Metropolis acceptance step}

    \STATE Compute
    $a\gets
    \min\left\{
    1,\exp\left[
    H(\vl,\mathbf p)
    -H(\vl^*,\mathbf p^*)
    \right]
    \right\}$

    \STATE Sample $u\sim\operatorname{Uniform}(0,1)$

    \IF{$u<a$}
        \STATE Set $\vl^{(s)}\gets\vl^*$
    \ELSE
        \STATE Set $\vl^{(s)}\gets\vl$
    \ENDIF

    \IF{$s>M_0$}

        \STATE Set $m\gets s-M_0$

        \STATE Construct
        $L^{(m)}\gets L(\vl^{(s)})$

        \STATE Store
        $\Thetab^{(m)}
        \gets L^{(m)}(L^{(m)})^\top$

    \ENDIF

\ENDFOR

\STATE \textbf{return}
$\{\Thetab^{(m)}\}_{m=1}^M$

\end{algorithmic}
\end{algorithm}

\subsection{Convergence Diagnostics and Practical Guidance}

The efficiency and reliability of HMC sampling depend on appropriate choices of the step size, number of leapfrog steps, and mass matrix. The step size $\epsilon$ controls the numerical integration error, while the number of leapfrog steps $K$ determines the length of the simulated Hamiltonian trajectory. Smaller step sizes generally improve numerical accuracy at the expense of computational efficiency, whereas excessively large step sizes may lead to low acceptance probabilities or unstable trajectories.
By default, we use an identity mass matrix, $\mathbf M=\mathbf I_p$, corresponding to independent standard normal momentum variables. For higher-dimensional settings, a diagonal or suitably adapted mass matrix may improve sampling efficiency by accounting for differences in scale and dependence among the unconstrained parameters.

The Metropolis acceptance rate provides a useful diagnostic for tuning the leapfrog integrator. A target acceptance rate of approximately $0.65$ can serve as an initial guideline, with the step size adjusted during warm-up to approach this target. Following warm-up, the tuning parameters are held fixed, and the retained posterior samples are used to approximate expectations in the Monte Carlo E-step.

Sampling performance can be assessed using trace plots, autocorrelation functions, and effective sample sizes for selected unconstrained parameters and derived network quantities. When multiple chains are available, the potential scale reduction statistic $\widehat{R}$ provides an additional diagnostic of convergence and mixing. Hamiltonian energy errors and numerical divergences may also be monitored to identify integration difficulties. If diagnostics indicate inadequate mixing or numerical instability, the step size, trajectory length, or warm-up duration may be adjusted before retaining posterior samples.

\section*{Appendix C: Gradient Derivations for Block Coordinate Optimization}

At each iteration $k$ of the block coordinate optimization (BCO) problem, the updates for parameters $\Thetab$ and $\Wb$ are performed conditionally on the current value of the other parameter. Denote
\begin{align*}
\overline{\Thetab}_i^{(t)}
&=
\frac{1}{M}\sum_{m=1}^M \Thetab_i^{(m,t)},\quad
\Ab_i(\Wb, \Thetab)
:=
\Thetab + \vech^{-1}(\Wb \Zb_i).
\end{align*}
The update for $\Wb$ has the following form
\begin{align}
\Wb^{(k+1)}
&=
\argmin_{\Wb}
\sum_{i=1}^n 
\Bigg[
\tr\left\{
\left(
\Ab_i\left(\Wb, \Thetab^{(k)}\right)
\right)^{-1}
\overline{\Thetab}_i^{(t)}
\right\}
+
\log \det \Ab_i\left(\Wb, \Thetab^{(k)}\right)
\Bigg].
\label{eq:bcd_update_W}
\end{align}
Similarly, given $\Wb^{(k+1)}$, the update for $\Thetab$ is
\begin{align}
\Thetab^{(k+1)}
&=
\argmin_{\Thetab \succ 0}
\sum_{i=1}^n 
\Bigg[
\tr \left\{
\left(
\Ab_i\left(\Wb^{(k + 1)}, \Thetab \right)
\right)^{-1}
\overline{\Thetab}_i^{(t)}
\right\}
+
\log \det \Ab_i\left(\Wb^{(k + 1)}, \Thetab \right)
\Bigg].
\label{eq:bcd_update_Theta}
\end{align}

Both subproblems are optimized using mini-batch Adam. In the $\Wb$ update, $\Thetab$ is held fixed at $\Thetab^{(k)}$. For each subject $i$, the gradient of the objective with respect to $\Ab_i$ is
\begin{align*}
\Gb_i
&=
\Ab_i\left(\Wb, \Thetab^{(k)}\right)^{-1} -
\Ab_i\left(\Wb, \Thetab^{(k)}\right)^{-1}\overline{\Thetab}_i^{(t)}\Ab_i\left(\Wb, \Thetab^{(k)}\right)^{-1}.
\end{align*}
Let $\gb_i$ denote the lower-triangular vector representation of $\Gb_i$, where the diagonal entries are copied once and the off-diagonal entries are summed across the corresponding symmetric positions. Since $\Wb \Zb_i$ is the vectorized lower-triangular representation of $\Ab_i(\Wb)-\Thetab^{(k)}$, the stochastic gradient used in the Adam update is
\begin{align*}
\nabla_{\Wb} \hat{Q}_{\mathcal{B}}(\Wb)
&=
\frac{1}{|\mathcal{B}|}
\sum_{i\in\mathcal{B}}
\gb_i \Zb_i^\top.
\end{align*}

For the $\Thetab$ update, $\Wb$ is fixed at $\Wb^{(k+1)}$. The mini-batch gradient with respect to $\Thetab$ is then
\begin{align*}
\nabla_{\Thetab} \hat{Q}_{\mathcal{B}}(\Thetab)
&=
\frac{1}{|\mathcal{B}|}
\sum_{i\in\mathcal{B}}
\left[
\Ab_i\left(\Wb^{(k + 1)}, \Thetab \right)^{-1}
-
\Ab_i\left(\Wb^{(k + 1)}, \Thetab \right)^{-1}\overline{\Thetab}_i^{(t)}\Ab_i\left(\Wb^{(k + 1)}, \Thetab \right)^{-1}
\right].
\end{align*}
To enforce positive definiteness, $\Thetab$ is parameterized using a Cholesky-type factorization,
$
\Thetab
=
\Lb\Lb^\top,
$,
where $\Lb$ is lower triangular with positive diagonal entries. The diagonal entries are obtained through a soft-plus transformation of unconstrained parameters. Then the gradient with respect to $\Lb$ is
\begin{align*}
\nabla_{\Lb} \hat{Q}_{\mathcal{B}}
&=
(\nabla_{\Thetab} \hat{Q}_{\mathcal{B}}(\Thetab)+\nabla_{\Thetab} \hat{Q}_{\mathcal{B}}(\Thetab)^\top)\Lb.
\end{align*}
The gradient is then mapped to the unconstrained Cholesky parameters using the derivative of the softplus transformation for the diagonal entries.

For both the $\Wb$ and $\Thetab$ subproblems, Adam updates are applied using the corresponding mini-batch gradient $\Hb_s$ at inner iteration $s$. The first and second moment estimates are updated as
\begin{align*}
\mb_s
&=
\lambda_1 \mb_{s-1}
+
(1-\lambda_1)\Hb_s,\quad
\vb_s
=
\lambda_2 \vb_{s-1}
+
(1-\lambda_2)(\Hb_s\odot \Hb_s),
\end{align*}
with bias-corrected estimates
\begin{align*}
\widehat{\mb}_s
&=
\frac{\mb_s}{1-\lambda_1^s},\quad
\widehat{\vb}_s
=
\frac{\vb_s}{1-\lambda_2^s}.
\end{align*}
Here, $\lambda_1$ and $\lambda_2$ are Adam momentum parameters, set to the standard default values \(\rho_1=0.9\) and \(\rho_2=0.999\). The optimization parameter is then updated according to
\begin{align*}
\etab_{s+1}
&=
\etab_s - \gamma_s
\frac{\widehat{\mb}_s}
{\sqrt{\widehat{\vb}_s}+\epsilon},
\end{align*}
where $\etab_s$ denotes the current optimization parameter, corresponding to either $\Wb$ or the unconstrained Cholesky parameters for $\Thetab$, $\gamma_s$ is the learning rate at iteration $s$, and $\epsilon$ is a small numerical stability constant. Convergence of the inner Adam optimization is assessed using the change in the corresponding optimization parameter and the objective value. Once the inner optimization satisfies the convergence criterion, the final inner iterate is taken as the subproblem solution for the current BCO iteration $k + 1$.

The BCO procedure is iterated until convergence, which is assessed based on improvement in the objective value together with changes in $\Thetab$ and $\Wb$. The final accepted values are then taken as the updated network parameters $\Thetab^{(t+1)}$ and $\Wb^{(t+1)}$. We then optimize the objective with respect to b, conditional on the fitted network parameters. This gives a separate one-dimensional optimization problem. The gradient with respect to b is derived below, and the update is carried out using Adam. 

\begin{align*}
\frac{\partial \hat{Q}_{i}(b)}{\partial b}
&=
-\frac{1}{2M}
\sum_{m = 1}^M
\log \det \Thetab_i^{(m)}
+
\frac{1}{2}
\operatorname{tr}
\left[
\Ab_i\left(\Thetab^{(t + 1)}, \Wb^{(t + 1)}\right)^{-1}
\overline{\Thetab}_i^{(t)}
\right]  \\
&\quad
+
\frac{1}{2}
\log \det
\Ab_i\left(\Thetab^{(t + 1)}, \Wb^{(t + 1)}\right)
+
\frac{1}{2}r\log 2
-
\frac{1}{2}r(\log b+1)  \\
&\quad
+
\frac{1}{2}
\sum_{j=1}^{r}
\psi
\left(
\frac{b+1-j}{2}
\right),
\end{align*}

\section*{Appendix D: Confidence Interval Construction Using Louis' Method}
To quantify uncertainty in the parameter estimates, we use Louis' method to approximate the observed information matrix in the presence of latent subject-specific precision matrices.  Let
\[
\thetab
=
\left(
\alphab^\top,
\betab^\top,
\operatorname{vech}(\Thetab)^\top,
\operatorname{vec}(\Wb^\top)^\top,
\beta_0,
\sigma,
b
\right)^\top
\]
The observed log-likelihood is
$$
l_i(\thetab) = \log p(y_i, \Xb_i|\Zb_i, \thetab) = \log \int p(y_i, 
\Xb_i, \Thetab_i|\Zb_i, \thetab) \ud \Thetab_i
$$
Define the complete-data score and Hessian:
$$
S_i(\thetab, \Thetab_i) = \nabla_{\thetab} \log p(y_i, \Xb_i, \Thetab_i | \Zb_i, \thetab), \quad \quad
H_i(\thetab, \Thetab_i) = \nabla_{\thetab}^2 \log p(y_i, \Xb_i, \Thetab_i | \Zb_i, \thetab)
$$
let $q_{\thetab}(\Thetab_i)$ denote the posterior $p(\Thetab_i|y_i, \Xb_i, \Zb_i, \thetab)$
\begin{align*}
\nabla_{\thetab} l_i(\thetab) 
=
\frac{\int \nabla_{\thetab} p(y_i, \Xb_i, \Thetab_i | \Zb_i, \thetab) \ud \Thetab 
_i}{\int  p(y_i, \Xb_i, \Thetab_i | \Zb_i, \thetab)\ud \Thetab_i}
=
\int \frac{p(y_i, \Xb_i, \Thetab_i | \Zb_i, \thetab)}{p(y_i, \Xb_i|\Zb_i, \thetab)} \nabla_{\thetab} \log p(y_i, \Xb_i, \Thetab_i | \Zb_i, \thetab) \ud \Thetab_i
=
\EE_{q_{\thetab}(\Thetab_i)} \left[S_i(\thetab, \Thetab_i)\right]
\end{align*}
Then differentiate the expectation
\begin{align*}
\nabla_{\thetab} \EE_{q_{\thetab}(\Thetab_i)} \left[S_i(\thetab, \Thetab_i)\right]
&=
 \EE_{q_{\thetab}(\Thetab_i)} \left[\nabla_{\thetab} S_i(\thetab, \Thetab_i)\right] +
 \Cov_{q_{\thetab}(\Thetab_i)} \left(S_i(\thetab, \Thetab_i), \nabla_{\thetab} \log q_{\thetab}(\Thetab_i)\right)
\end{align*}
We then express $\nabla_{\thetab} \log q_{\thetab}(\Thetab_i)$ via complete-data score, because $p(\Thetab_i|y_i, \Xb_i, \Zb_i, \thetab) = \frac{p(y_i, \Xb_i, \Thetab_i |\Zb_i, \thetab)}{p(y_i, \Xb_i | \Zb_i, \thetab)}$
\begin{align*}
\nabla_{\thetab} \log q_{\thetab}(\Thetab_i)
&= \nabla_{\thetab}  \log p(y_i, \Xb_i, \Thetab_i |\Zb_i, \thetab)
- 
\nabla_{\thetab} \log p(y_i, \Xb_i | \Zb_i, \thetab)
\\&=
S_i(\thetab, \Thetab_i) - \nabla_{\thetab} l_i(\thetab)
\end{align*}
Plugging in and note that $\nabla_{\thetab} l_i(\thetab)$ is a constant w.r.t. $\Thetab_i$
$$
\Cov_{q_{\thetab}(\Thetab_i)} \left(S_i(\thetab, \Thetab_i), \nabla_{\thetab} \log q_{\thetab}(\Thetab_i)\right) = \Var_{q_{\thetab}(\Thetab_i)} \left[S_i(\thetab, \Thetab_i)\right]
$$
Therefore
$$
\nabla_{\thetab}^2 l_i(\thetab) =  \EE_{q_{\thetab}(\Thetab_i)} \left[H_i(\thetab, \Thetab_i)\right] + \Var_{q_{\thetab}(\Thetab_i)} \left[S_i(\thetab, \Thetab_i)\right]
$$
Under standard maximum  likelihood regularity conditions, and assuming that the EM algorithm yields a consistent local maximizer of the observed-data log-likelihood, the resulting estimator satisfies
$$
\sqrt{n}\left(\hat{\thetab}_{\mathrm{MLE}} - \thetab_0\right) \dot{\sim}
 N\left(0, I(\thetab_0)^{-1}\right)
$$
where $\thetab_0$ denote the true parameter value that generate the data, and 
\begin{align*}
I(\thetab_0) = \lim_{n \to \infty} \frac{1}{n} I_n(\thetab_0) 
=
\lim_{n \to \infty}
-\frac{1}{n}\sum_{i = 1}^n\left\{ \EE_{q_{\thetab}(\Thetab_i)} \left[H_i(\thetab, \Thetab_i)\right] 
+
\Var_{q_{\thetab}(\Thetab_i)} \left[S_i(\thetab, \Thetab_i)\right]\right\}
\end{align*}
Because the true parameter value $\thetab_0$ is unknown in practice, we evaluate the Louis observed information at the fitted estimate $\widehat{\thetab}_{\mathrm{MLE}}$. We approximate $I_n(\widehat{\thetab}_{\mathrm{MLE}})$ using $M$ posterior samples $\{\Thetab_i^{(m)}\}_{m = 1}^M$ generated from $p(\Thetab_i|y_i, \Xb_i, \Zb_i, \widehat{\thetab}_{\mathrm{MLE}})$. The Monte Carlo approximation for the expected Hessian term is
\begin{align*}
\EE_{p(\Thetab_i|y_i, \Xb_i, \Zb_i, \widehat{\thetab}_{\mathrm{MLE}})} \left[H_i(\widehat{\thetab}_{\mathrm{MLE}}, \Thetab_i)\right] 
\approx
\frac{1}{M}\sum_{m = 1}^M H_i\left(\widehat{\thetab}_{\mathrm{MLE}},  \Thetab_i^{(m)}\right)
\end{align*}
And the Monte Carlo score variance is
\begin{align*}
\Var_{p(\Thetab_i|y_i, \Xb_i, \Zb_i, \hat{\thetab}_\mathrm{MLE})}\left[S_i(\hat{\thetab}_{\mathrm{MLE}}, \Thetab_i)\right]
\approx
\frac{1}{M}
\sum_{m=1}^M
\left(\Sb\left(\hat{\thetab}_\mathrm{MLE},  \Thetab_i^{(m)}\right) - \bar{\Sb}_i\right)
\left(\Sb\left(\hat{\thetab}_\mathrm{MLE},  \Thetab_i^{(m)}\right) - \bar{\Sb}_i\right)^\top .
\end{align*}
where $\bar{\Sb}_{i} = \frac{1}{M} \sum_{m=1}^M \Sb\left(\hat{\thetab}_\mathrm{MLE},  \Thetab_i^{(m)}\right)$. A Wald-type $(1 - \alpha)$-level confidence interval for component $\thetab_{j}$ is then
\begin{align*}
\widehat{\thetab}_{\mathrm{MLE},j}
\pm
z_{1 - \alpha / 2} \sqrt{\left[\hat{I}_n(\hat{\thetab}_\mathrm{MLE})^{-1}\right]_{j, j}}
\end{align*}

When the estimated observed information matrix is not positive definite or exhibits numerical instability, diagonal scaling followed by eigenvalue regularization may be applied to facilitate stable inversion. The positive diagonal scaling matrix $\Db$ can be constructed using parameter magnitudes, observed information, or the expected complete-data Hessian. We recommend Hessian-based scaling:
\[
\Db=\operatorname{diag}(d_1,\ldots,d_p),
\qquad
d_j=\max\left\{
[\Ab_{\mathrm{Louis}}]_{jj},
\varepsilon_{\mathrm{scale}}
\right\},
\]
where $\Ab_{\mathrm{Louis}}$ is the negative expected complete-data Hessian and $\varepsilon_{\mathrm{scale}}>0$
is a small numerical threshold. This choice reflects parameter-specific curvature while avoiding potential instability from cancellation between the two Louis information components. When regularization is needed, the symmetrized information matrix is scaled, and eigenvalues below a threshold $\tau>0$ are replaced by $\tau$ to ensure positive definiteness. The regularized matrix is then inverted, and the covariance estimate is transformed back to the original parameter scale. Otherwise, the covariance matrix is estimated directly from the inverse of the observed information matrix. The complete procedure is summarized in Algorithm~\ref{alg:LouisCI}.

\begin{algorithm}[t]
\caption{Confidence Interval Construction Using Louis' Method}
\label{alg:LouisCI}
\small
\begin{algorithmic}[1]
\REQUIRE Observed data $\{(\X_i,y_i,\Z_i)\}_{i=1}^n$;
fitted parameters $\widehat{\thetab}$;
number of posterior samples $M$;
significance level $\delta$;
positive diagonal scaling matrix $\Db$;
eigenvalue regularization threshold $\tau>0$
\ENSURE Wald confidence intervals for the components of $\thetab$

\FOR{$i=1,\ldots,n$}
    \STATE Draw posterior samples
    $\{\Thetab_i^{(m)}\}_{m=1}^M
    \sim p(\Thetab_i\mid y_i,\X_i,\Z_i,
    \widehat{\thetab})$.

    \FOR{$m=1,\ldots,M$}
        \STATE Compute the complete-data score
        and Hessian at $\widehat{\thetab}$:
        \[
        \begin{aligned}
        \Sb_i^{(m)}
        &=
        \left.
        \nabla_{\thetab}
        \log p(y_i,\X_i,\Thetab_i^{(m)}
        \mid\Z_i,\thetab)
        \right|_{\thetab=\widehat{\thetab}},
        \\
        \Hb_i^{(m)}
        &=
        \left.
        \nabla_{\thetab}^2
        \log p(y_i,\X_i,\Thetab_i^{(m)}
        \mid\Z_i,\thetab)
        \right|_{\thetab=\widehat{\thetab}}.
        \end{aligned}
        \]
    \ENDFOR

    \STATE Compute the posterior mean score
    and Hessian:
    \[
    \bar{\Sb}_i
    =
    \frac{1}{M}\sum_{m=1}^M\Sb_i^{(m)},
    \qquad
    \bar{\Hb}_i
    =
    \frac{1}{M}\sum_{m=1}^M\Hb_i^{(m)}.
    \]

    \STATE Estimate the posterior score covariance:
    \[
    \widehat{\mathbf V}_i
    =
    \frac{1}{M}\sum_{m=1}^M
    (\Sb_i^{(m)}-\bar{\Sb}_i)
    (\Sb_i^{(m)}-\bar{\Sb}_i)^\top.
    \]
\ENDFOR

\STATE \textbf{Construct the Louis information matrix:}
\[
\widehat{\Ib}
=
-\frac{1}{n}\sum_{i=1}^n
\left(
\bar{\Hb}_i+\widehat{\mathbf V}_i
\right).
\]

\STATE \textbf{Symmetrize and scale the information matrix:}
\[
\widehat{\Ib}_{\mathrm{sym}}
=
\frac{1}{2}
\left(\widehat{\Ib}+\widehat{\Ib}^\top\right),
\qquad
\widehat{\Ib}_{\mathrm{scaled}}
=
\Db^\top\widehat{\Ib}_{\mathrm{sym}}\Db.
\]

\STATE \textbf{Perform eigenvalue regularization:}
\[
\widehat{\Ib}_{\mathrm{scaled}}
=
\mathbf Q\boldsymbol\Lambda\mathbf Q^\top,
\qquad
\boldsymbol\Lambda
=
\operatorname{diag}(\lambda_1,\ldots,\lambda_d),
\]
where $d=\dim(\thetab)$.

\STATE Set
$\widetilde{\lambda}_j
=\max(\lambda_j,\tau)$
for $j=1,\ldots,d$, and construct
\[
\widetilde{\Ib}_{\mathrm{scaled}}
=
\mathbf Q
\operatorname{diag}(\widetilde{\lambda}_1,
\ldots,\widetilde{\lambda}_d)
\mathbf Q^\top.
\]

\STATE \textbf{Estimate the covariance matrix
on the original parameter scale:}
\[
\widehat{\Cov}(\widehat{\thetab})
=
\frac{1}{n}
\Db\widetilde{\Ib}_{\mathrm{scaled}}^{-1}
\Db^\top.
\]

\STATE Compute standard errors:
\[
\widehat{\SE}(\widehat{\theta}_j)
=
\sqrt{
\left[
\widehat{\Cov}(\widehat{\thetab})
\right]_{jj}
},
\qquad j=1,\ldots,d.
\]

\STATE \textbf{Construct Wald confidence intervals:}
\[
\mathrm{CI}_j
=
\left[
\widehat{\theta}_j
-
z_{1-\delta/2}\widehat{\SE}(\widehat{\theta}_j),
\;
\widehat{\theta}_j
+
z_{1-\delta/2}\widehat{\SE}(\widehat{\theta}_j)
\right].
\]

\STATE \textbf{return}
$\{\mathrm{CI}_j\}_{j=1}^d$

\end{algorithmic}
\end{algorithm}

\section*{Appendix E: Simulation Data Generation}

Simulation studies were conducted with sample sizes of $n=3000$ and $n=5000$, with 200 replicates per setting and predictor dimension $r=5$. The population-level precision matrix $\Thetab$ was generated with diagonal entries sampled from $\mathrm{Uniform}(1,2)$ and symmetric off-diagonal entries from $N(0,0.5^2)$, with positive definiteness ensured when necessary. The covariate-effect matrix $\Wb$ was generated with entries sampled from $N(0,0.1)$. The proposed model assumes that the population-level network structure is the dominant component, with individual-specific variation representing relatively small perturbations. Accordingly, the entries of $\Wb$ were chosen to be small in magnitude relative to those of $\Thetab$.

For each subject, the external covariate was generated as $\Z_i \sim N(0,1)$, consistent with the use of standardized
covariates. In practice, standardizing external covariates before model fitting is recommended to improve numerical stability. Subject-specific precision matrices and predictors were generated according to the proposed hierarchical model, with Wishart degrees of freedom $b=500$. The regression coefficients $\betab$ and network--outcome coefficients
$\alphab$ were sampled from $\mathrm{Uniform}(-1,1)$ and $\mathrm{Uniform}(-3,3)$, respectively, with $\beta_0=0$ and $\sigma=0.1$. Continuous outcomes were then generated from the specified regression model. Estimation accuracy and uncertainty quantification were evaluated using bias, RMSE, and confidence interval coverage. The complete simulation settings are summarized in Table~\ref{tab:simulation_design}.

\begin{table}[htbp]
\centering
\caption{Simulation design for evaluating the hierarchical graphical regression model.}
\label{tab:simulation_design}
\begin{tabular}{ll}
\hline
Quantity & Setting \\
\hline
Sample sizes & \(n=3000\), \(n=5000\) \\
Simulation replicates & 200 per sample size setting \\
Predictor dimension & \(r=5\) \\
External covariate & \(\Z_i \sim N(0,1)\) \\
Outcome error standard deviation & \(\sigma=0.1\) \\
Wishart degrees-of-freedom parameter & \(b=500\) \\
Intercept & \(\beta_0=0\) \\
Covariate effect on precision center & \(\Wb_{jk} \sim N(0,0.1)\) \\
Partial-correlation coefficients & \(\alphab_j \sim \text{Uniform}(-3,3)\) \\
Predictor regression coefficients & \(\betab_j \sim \text{Uniform}(-1,1)\) \\
Diagonal entries of \(\Thetab\) & \(\Theta_{jj} \sim \text{Uniform}(1,2)\) \\
Off-diagonal entries of \(\Thetab\) & \(\Theta_{jk} \sim N(0,0.5^2),\ j \neq k\) \\
Inference & Louis-method and empirical confidence intervals \\
Performance metrics & Bias, RMSE, and coverage \\
\hline
\end{tabular}
\end{table}

\end{document}